\documentclass[english,longbibliography,aps,prl,reprint,groupedaddress]{revtex4-2}

\usepackage[latin1]{inputenc}
\usepackage{amsmath}
\usepackage{amssymb}
\usepackage{mathtools}
\usepackage{graphicx}
\usepackage{bm}
\usepackage[colorlinks,hyperindex]{hyperref}
\usepackage{comment}
\usepackage{multirow}
\usepackage{booktabs}
\usepackage{float}
\allowdisplaybreaks[4]
\newcommand{\mrlap}[1]{\mathpalette\mrlapaux{#1}}
\newcommand{\mrlapaux}[2]{\rlap{$#1#2$}}
\newcommand{\lfrac}[2]{\frac{#1}{\mrlap{#2}\hphantom{#1}}}
\begin{document}
\title{Multipole Collapse to Closed-Form Collinear Auger Cross Sections\\ in $LS$, $LSJ$, and Hybrid $LS/LSJ$ Coupling}
\author{T.~J.~M. Zouros}
\email{tzouros@physics.uoc.gr}
\affiliation{Department of Physics, University of Crete, GR-70013 Heraklion, Greece}

\date{\today}
\begin{abstract}
For autoionizing states produced in ion-atom collisions or by photon
excitation, Auger-electron emission at the collinear angles
$\theta_0=0^\circ$ and $180^\circ$ relative to the relevant symmetry
axis probes magnetic-substate-resolved production cross sections
through the measured single-differential cross sections (SDCSs).
This connection, however, is obscured by the standard multipole
expansion $\sum_{\substack{k=0,\mathrm{even}}}^{k_{\max}}
a_k P_k(\cos\theta)$ of the angular distribution, whose conventional
evaluation requires calculating the anisotropy coefficients $a_k$
separately.
We show that the complete even-rank multipole sum
$\mathcal{S}\equiv 1+a_2+a_4+\cdots+a_{k_{\max}}$, which governs
the collinear SDCS, collapses exactly to compact analytical
expressions. These expressions apply to general
$^{2S+1}\!L_J \to {}^{2S_f+1}\!{L_f}_{J_f}$ transitions in $LS$,
$LSJ$, and hybrid $LS/LSJ$ coupling, retaining all allowed Auger
partial waves and their coherent interference, also providing an
exact sum-rule check on computed $a_k$.
The resulting compact SDCS expressions enable direct quantitative
comparisons with measured collinear SDCSs, while exposing the
otherwise well-hidden geometrical restrictions
$|M_L|\leq\min(L,L_f)$ in $LS$,
$|M_J|\leq\min(J,J_f+\tfrac12)$ in $LSJ$, and
$|M_L|\leq\min(L,S+J_f+\tfrac12)$ in hybrid coupling.
\end{abstract}
\maketitle
\paragraph*{Introduction.}

Magnetic-substate populations determine the alignment and orientation of excited atomic states and reveal production dynamics inaccessible from total cross sections alone.
Their characterization is important in laboratory atomic physics,
astrophysics, fusion plasmas~\cite{fan73a,bal00b,loh09a,and17a},
and photoionization~\cite{schm97a}.

For autoionizing states, Auger-electron angular distributions
(AADs) provide access to magnetic-substate populations.
Measurements at different emission angles $\theta$, defined
with respect to the relevant symmetry axis, have revealed
alignment and magnetic-substate-selective production in
ion--atom collisions, for both projectile~\cite{sto87a,fri12a}
and target~\cite{sul97a} emission, and following
photoexcitation or photoionization~\cite{schm94b,schm97a,ued98a};
see, e.g., Refs.~\cite{ber84a,ben90a,sar90a,hol91a,ric91a,pri93a,kab94a,ben94a,ued98a,hil98b}.
The resulting Auger anisotropies reflect the alignment of
the autoionizing state, independently of whether it was
produced by particle impact or photon excitation~\cite{mehl90a}. The
quantization axis is determined by the excitation geometry:
the incident beam direction in ion--atom collisions or the
linear-polarization direction in photoexcitation.
At the collinear angles $\theta=\theta_0=0^\circ$ or
$180^\circ$, however, the angular factors simplify, imposing exact restrictions on the
contributing magnetic substates.

Early zero-degree Auger projectile spectroscopy (ZAPS)~\cite{zou97a} measurements often inferred total production cross sections from the measured single-differential cross sections (SDCSs) by assuming isotropic Auger emission~\cite{ito85b,swe86a}. However, the anisotropy coefficients tabulated by Mehlhorn and Taulbjerg~\cite{mehl80a} in $LS$ coupling for $L=1$ and $L=2$ states decaying to $L_f=0$ imply, upon summation at zero degrees, enhancement factors of $3$ and $5$, respectively, for the $M_L=0$ contributions. These factors were subsequently recognized and used in the analysis of double-electron capture~\cite{zou87a} and transfer-excitation~\cite{zou88b} measurements.
This selectivity related the measured SDCSs of $P$ and $D$ states to their $M_L=0$ production cross sections~\cite{mad20a,lao22a,mad22a,lao24a}.

The simple pattern suggested that the zero-degree Auger SDCS in $LS$ coupling might obey $d\sigma_A^{LS}(\theta_0)/d\Omega=\xi[L]\,(2L+1)\,\sigma[L,M_L=0]/(4\pi)$ for arbitrary $L$ with $L_f=0$, where $\xi[L]$ is the Auger branching ratio, but this conjecture remained unproven.
Here we prove this identity and derive compact analytical expressions for the complete multipole sums and collinear SDCSs for general $L_f$ in $LS$, and in $LSJ$ and hybrid $LS/LSJ$ coupling. These results directly connect the measured collinear SDCSs to magnetic-substate-resolved production cross sections, while establishing an exact sum-rule check on $a_k$.

Resonant transfer and excitation (RTE) followed by Auger emission provides an instructive example of the importance of magnetic-substate-resolved production cross sections. The quasifree-electron character of RTE strongly favors the $M_L=0$ substate~\cite{bha90a,zou90b,zou92a}, and subsequent measurements established strong alignment and highly anisotropic Auger emission from RTE-produced $D$ states~\cite{ben90a}. For $L_f=0$, a pure $M_L=0$ population gives an AAD proportional to $|Y_{L0}(\theta,\phi)|^2$, with $|Y_{L0}(\theta_0,\phi)|^2=(2L+1)/4\pi$.
Consequently, zero-degree SDCS comparisons with
magnetic-substate-resolved theoretical predictions provide more
stringent tests of collision dynamics than assuming isotropic
Auger emission.

\paragraph*{Collinear contraction of the AAD.}
We consider an autoionizing state with angular momenta $L,S$
and, when fine structure is resolved, $J$, undergoing Auger
decay to a residual ionic state with $L_f,S_f,J_f$.
We specialize to ion--atom collisions involving an unpolarized
incident beam and target, for which the beam direction defines
the quantization axis and the AAD is axially symmetric~\cite{kab94a}.
Denoting by $\theta$ the emitter-frame angle between the
Auger-electron emission direction and the beam axis, the AAD
takes the standard form~\cite{ber77a,mehl80a,kab84a}
\begin{equation}
\lfrac{d\sigma_A}{d\Omega}(\theta)=\xi\,\frac{\sigma}{4\pi}\,\sum_{\substack{k=0\\k\,\mathrm{even}}}^{k_{\max}}a_k P_k(\cos\theta),
\label{eq:PRL_AAD_general}
\end{equation}
with $a_0=1$.
Here $\sigma$ is the total production cross section and
$\xi\equiv A_a/\Gamma$ the Auger branching ratio,
with $A_a$ and $\Gamma$ the partial Auger and total decay rates.
The parameter
$k_{\max}$ is the highest even multipole rank allowed by the
angular-momentum couplings of production and decay.

At the collinear angles $\theta_0=0^\circ,180^\circ$, $P_k(\cos\theta_0)=1$
for all even $k$. The complete multipole sum
\begin{equation}
\mathcal S\equiv\sum_{\substack{k=0\\k\,\mathrm{even}}}^{k_{\max}}a_k
=1+a_2+a_4+\ldots+a_{k_{\max}}
\end{equation}
therefore reduces Eq.~\eqref{eq:PRL_AAD_general} simply to
\begin{equation}
\lfrac{d\sigma_A}{d\Omega}(\theta_0)=\xi\,\frac{\sigma}{4\pi}\,\mathcal S .
\label{eq:PRL_AAD_collinear_general}
\end{equation}%
Throughout, $\mathcal S$ denotes the complete multipole sum,
distinct from the spin quantum number $S$.

General expressions for $a_k$ are well-established in $LSJ$~\cite{cle74a}
and $LS$~\cite{mehl80a} coupling. At $\theta_0$, the SDCS depends only
on their complete sum $\mathcal S$. Here we derive compact analytical
expressions for $\mathcal S$ in $LS$, $LSJ$, and hybrid
$LS/LSJ$~\cite{zou26b} coupling, yielding collinear SDCSs and an exact
sum-rule check on $a_k$, while exposing the geometrical restrictions on
contributing magnetic substates.
Throughout, phase factors are retained in algebraic form and evaluated
only after combining exponents; the resulting phases are real ($\pm1$).
Key steps follow; full derivations are in the Supplemental Material (SM).

\paragraph*{$LS$ coupling: explicit reduction.}
For the axially symmetric, reflection-symmetric collision geometry, the normalized orbital alignment is~\cite{ber77a,kab94a}
{\small\begin{align}
\mathcal A_{k0}[L]
&=\frac{\hat L\,\hat k}{\sigma[L]}
\!\!\!\sum_{M_L=-L}^{L}\!\!\!\!\!(-1)^{L-M_L}
{\setlength{\arraycolsep}{1pt}\begin{pmatrix}L&L&k\\M_L&-\!M_L&0\end{pmatrix}}\,
\sigma[L,|M_L|],
\label{eq:calAk0L_def}
\end{align}}%
where $\hat x\equiv\sqrt{2x+1}$ and $\sigma[L]=\sum_{M_L=-L}^{L}\sigma[L,|M_L|]$ is the total production cross section. Reflection symmetry implies $\sigma[L,M_L]=\sigma[L,-M_L]\equiv\sigma[L,|M_L|]$, where $\sigma[L,|M_L|]$ denotes the production cross section of each magnetic substate, not the sum over the $\pm M_L$ pair.

The intrinsic Auger anisotropy~\cite{mehl80a,kab94a} is
{\small
\begin{align}
\alpha_k[L,L_f]
&=\frac{(-1)^{L+L_f}\hat L\hat k}{\mathcal M_{\rm tot}^{LS}}
\sum_{l,l'}\hat l\hat l'
{\begin{Bmatrix}L&l&L_f\\l'&L&k\end{Bmatrix}}
{\begin{pmatrix}l&l'&k\\0&0&0\end{pmatrix}}
\nonumber\\[-2pt]
&\quad\times|\mathcal M_l||\mathcal M_{l'}|
\cos(\delta_l-\delta_{l'}),
\label{eq:alphakLLf3j_def}
\end{align}
}%
where $l$ is the orbital angular momentum of the emitted Auger electron, $\mathcal M_l=|\mathcal M_l|e^{i\delta_l}$ is the corresponding reduced Auger matrix element with phase $\delta_l$, and $\mathcal M_{\rm tot}^{LS}\equiv\sum_l|\mathcal M_l|^2$. The $LS$ anisotropy coefficients factorize as~\cite{mehl90a,kab07a} $a_k[L,L_f]=\alpha_k[L,L_f]\mathcal A_{k0}[L]$, giving
\begin{align}
\mathcal S^{LS}[L,L_f]
&\equiv
\!\!\sum_{\substack{k=0\\k\,{\rm even}}}^{2L}\!\!a_k[L,L_f]
=
\!\!\sum_{\substack{k=0\\k\,{\rm even}}}^{2L}
\!\!\alpha_k[L,L_f]\mathcal A_{k0}[L].
\label{eq:S_LS_def}
\end{align}

Retaining all allowed Auger $l$ orbital partial waves and their coherent interference, direct substitution of Eqs.~\eqref{eq:calAk0L_def} and \eqref{eq:alphakLLf3j_def} into $\mathcal S^{LS}[L,L_f]$, followed by interchange of the $k$ and $(l,l')$ sums, gives
{\small
\begin{align}
\mathcal S^{LS}&[L,L_f]
=
\frac{\hat L^2}{\sigma[L]\,\mathcal M_{\rm tot}^{LS}}
\sum_{M_L=-L}^{L}(-1)^{L_f-M_L}\sigma[L,|M_L|]
\nonumber\\[-2pt]
&\quad\times\sum_{l,l'}\hat l\hat l'|\mathcal M_l||\mathcal M_{l'}|
\cos(\delta_l-\delta_{l'})\,\mathcal K_{ll'}[L,L_f;M_L].
\end{align}
}%
The interchange of sums isolates the multipole dependence in the geometrical kernel
{\setlength{\arraycolsep}{1pt}\begin{align}
\mathcal K_{ll'}[L,L_f;M_L]
&\equiv\sum_k\hat k^2
{\begin{pmatrix}L&L&k\\M_L&-M_L&0\end{pmatrix}}
{\begin{pmatrix}l&l'&k\\0&0&0\end{pmatrix}}
\nonumber\\[-2pt]&\quad\times
{\begin{Bmatrix}L&l&L_f\\l'&L&k\end{Bmatrix}}.
\label{eq:Kllp_def}
\end{align}}

Since parity conservation requires $l$ and $l'$ to have the same parity, the $3j$ symbol with zero projections vanishes for odd $k$, allowing the sum in Eq.~\eqref{eq:Kllp_def} to extend over all non-negative integer ranks. This $3j$--$3j$--$6j$ contraction~\cite{zar26a} can then be evaluated exactly (see SM), giving
{%
\begin{align}
\mathcal K_{ll'}[L,L_f;M_L]
&=(-1)^{L_f+M_L}
{\begin{pmatrix}L&l&L_f\\M_L&0&-M_L\end{pmatrix}}
\nonumber\\[-2pt]
&\quad\times
{\begin{pmatrix}L&l'&L_f\\M_L&0&-M_L\end{pmatrix}} .
\label{eq:Kllp_def_contracted}
\end{align}
}%
The phase in Eq.~\eqref{eq:Kllp_def_contracted} cancels the prefactor in the preceding expression for $\mathcal S^{LS}[L,L_f]$, and the remaining double partial-wave sum combines exactly into a coherent modulus squared. The complete collinear multipole sum therefore reduces to
\begin{align}
&\mathcal S^{LS}[L,L_f]
=
\frac{\hat L^2}{\sigma[L]\,\mathcal M_{\rm tot}^{LS}}
\sum_{M_L=-L}^{L}\sigma[L,|M_L|]
\nonumber\\[-2pt]
&\quad\times\left|\sum_l\hat l|\mathcal M_l|e^{i\delta_l}
{\begin{pmatrix}L&l&L_f\\M_L&0&-M_L\end{pmatrix}}\right|^2 .
\label{eq:S_LS_closed}
\end{align}

Substitution of Eq.~\eqref{eq:S_LS_closed} for $\mathcal S^{LS}[L,L_f]$ into the general collinear relation, Eq.~\eqref{eq:PRL_AAD_collinear_general}, cancels the total production cross section $\sigma[L]$ and gives the exact expression
\begin{align}
\lfrac{d\sigma_A}{d\Omega}&[L\rightarrow L_f](\theta_0)
=\xi[L]\frac{\hat L^2}{4\pi\,\mathcal M_{\rm tot}^{LS}}
\sum_{M_L=-L}^{L}\sigma[L,|M_L|]
\nonumber\\[-2pt]
&\quad\times\left|\sum_l\hat l|\mathcal M_l|e^{i\delta_l}
{\begin{pmatrix}L&l&L_f\\M_L&0&-M_L\end{pmatrix}}\right|^2 .
\label{eq:AAD_LS_zerodgrs_contracted_modulus2}
\end{align}%

\paragraph*{$LSJ$ coupling: explicit reduction.}

In direct analogy with the $LS$ treatment, the $LSJ$ anisotropy coefficients factorize~\cite{cle74a} into the alignment of the fine-structure level $J$ and the intrinsic anisotropy of its Auger decay~\cite{che92a},
\begin{align}
a_k[J,J_f]&=\alpha_k[J,J_f]\,\mathcal A_{k0}[J].
\label{eq:ak_LSJ}
\end{align}
For the axially symmetric, reflection-symmetric collision geometry, the normalized alignment is~\cite{ber77a}
{\small\begin{align}
\mathcal A_{k0}[J]
&=\frac{\hat J\,\hat k}{\sigma[J]}
\!\!\!\sum_{M_J=-J}^{J}\!\!\!\!(-1)^{J-M_J}
{\setlength{\arraycolsep}{1pt}\begin{pmatrix}J&J&k\\M_J&-\!M_J&0\end{pmatrix}}
\sigma[J,|M_J|],
\label{eq:calAk0J_def}
\end{align}}%
while the intrinsic anisotropy, retaining all Auger $(l,j)$
partial waves and their interference, is~\cite{cle74a,kab84a,che92a,loh09a}
{%
\begin{align}
\alpha_k[J,J_f]
&=\frac{(-1)^{J+J_f-\frac12}\hat J\hat k}
{\mathcal M_{\rm tot}^{LSJ}}
\sum_{l,j}\sum_{l',j'}(-1)^{l-l'}\hat l\hat l'\hat j\hat j'
\nonumber\\[-2pt]
&\quad\times
{\begin{pmatrix}l&l'&k\\0&0&0\end{pmatrix}}
{\begin{Bmatrix}J&j&J_f\\j'&J&k\end{Bmatrix}}
{\begin{Bmatrix}l&j&\frac12\\j'&l'&k\end{Bmatrix}}
\nonumber\\[-2pt]
&\quad\times|\mathcal M_{lj}||\mathcal M_{l'j'}|
\cos(\delta_{lj}-\delta_{l'j'}),
\label{eq:alphakJJf_def}
\end{align}
}%
where $\mathcal M_{lj}=|\mathcal M_{lj}|e^{i\delta_{lj}}$ and $\mathcal M_{\rm tot}^{LSJ}=\sum_{l,j}|\mathcal M_{lj}|^2$. The $LSJ$ anisotropy coefficients then give
\begin{align}
\mathcal S^{LSJ}[J,J_f]
&\equiv
\!\!\sum_{\substack{k=0\\k\,{\rm even}}}\!\!\!a_k[J,J_f]
=
\!\!\sum_{\substack{k=0\\k\,{\rm even}}}
\!\!\!\alpha_k[J,J_f]\mathcal A_{k0}[J].
\label{eq:S_LSJ_def}
\end{align}

Substitution of Eqs.~\eqref{eq:calAk0J_def} and \eqref{eq:alphakJJf_def} and interchange of the multipole and continuum-channel sums give
{\small
\begin{align}
\mathcal S^{LSJ}[J,J_f]
&=\frac{\hat J^2}{\sigma[J]\,\mathcal M_{\rm tot}^{LSJ}}
\!\!\!\!\sum_{M_J=-J}^{J}\!\!(-1)^{-M_J}\sigma[J,|M_J|](-1)^{\frac12-J_f}
\nonumber\\[-2pt]
&\quad\times\sum_{j,j'}\hat j\hat j'\sum_{l,l'}(-1)^{l-l'}
|\mathcal M_{lj}||\mathcal M_{l'j'}|
\nonumber\\[-2pt]&\quad\times
\cos(\delta_{lj}-\delta_{l'j'})
\,\mathcal C_{ll'jj'}[J,J_f;M_J],
\end{align}
}%
where the entire $k$ dependence is contained in
{\small
\begin{align}
\mathcal C_{ll'jj'}[J,J_f;M_J]
&\equiv\hat l\hat l'\sum_k\hat k^2
{\begin{pmatrix}J&J&k\\M_J&-M_J&0\end{pmatrix}}
{\begin{pmatrix}l&l'&k\\0&0&0\end{pmatrix}}
\nonumber\\[-2pt]&\quad\times
{\begin{Bmatrix}J&j&J_f\\j'&J&k\end{Bmatrix}}
{\begin{Bmatrix}l&j&\frac12\\j'&l'&k\end{Bmatrix}} .
\label{eq:Cllpjjp_LSJ_def}
\end{align}
}%
As in the $LS$ case, the zero-projection $3j$ symbol eliminates odd $k$ contributions. The spin-angular recoupling can then be carried out analytically, as detailed in the SM. Using $\sigma[J,M_J]=\sigma[J,-M_J]=\sigma[J,|M_J|]$, the complete multipole sum reduces to the coherent form
{\small
\begin{align}
&\mathcal S^{LSJ}[J,J_f]
=\frac{\hat J^2}{\sigma[J]\,\mathcal M_{\rm tot}^{LSJ}}
\sum_{M_J=-J}^{J}\sigma[J,|M_J|]
\label{eq:S_LSJ_closed}\\[-2pt]
&\quad\times\Biggl|\sum_{l,j}(-1)^{l+j+\frac12}\hat j
|\mathcal M_{lj}|e^{i\delta_{lj}}
{\begin{pmatrix}J&j&J_f\\M_J&\frac12&-(M_J+\frac12)\end{pmatrix}}\Biggr|^2 .\nonumber
\end{align}
}%
Substitution of Eq.~\eqref{eq:S_LSJ_closed} for $\mathcal S^{LSJ}[J,J_f]$ into Eq.~\eqref{eq:PRL_AAD_collinear_general} cancels $\sigma[J]$ and gives the exact general collinear SDCS
{\small
\begin{align}
&\lfrac{d\sigma_A}{d\Omega}[J\rightarrow J_f](\theta_0)
=\frac{\xi[J]\hat J^2}{4\pi\,\mathcal M_{\rm tot}^{LSJ}}
\sum_{M_J=-J}^{J}\sigma[J,|M_J|]\label{eq:AAD_LSJ_zerodgrs_singleQ_explicit}\\[-2pt]
&\quad\times\Biggl|\sum_{l,j}(-1)^{l+j+\frac12}\hat j
|\mathcal M_{lj}|e^{i\delta_{lj}}
{\begin{pmatrix}J&j&J_f\\M_J&\frac12&-(M_J+\frac12)\end{pmatrix}}\Biggr|^2 .
\nonumber
\end{align}
}%

\paragraph*{Hybrid $LS/LSJ$ coupling: explicit reduction.}
The $LS$ production alignment is projected onto the resolved fine-structure level $J$, while the Auger decay is treated in $LSJ$ coupling~\cite{zou26b}. This distinction is particularly relevant to low-$Z$ states such as $1s2s2p\,{}^{4}\!P_J$, whose production is governed predominantly by the spin-independent Coulomb interaction, whereas their Auger decay proceeds through the spin-dependent Breit interaction~\cite{dav89a,zou26b}.
The anisotropy coefficients therefore factorize as
\begin{align}
a_k[L,S,J,J_f]
&=
\alpha_k[J,J_f]\,
\mathcal A_{k0}^{\rm proj}[L,S,J],
\label{eq:ak_hybrid}
\end{align}
with the projected alignment~\cite{kab94a}
{\small
\begin{align}
\mathcal A_{k0}^{\rm proj}[L,S,J]
&=
(-1)^{L+S+J+k}\hat L\hat J
{\begin{Bmatrix}L&J&S\\J&L&k\end{Bmatrix}}
\mathcal A_{k0}[L].
\label{eq:hybrid_projected_alignment}
\end{align}
}%
This projection is equivalent to applying the Percival--Seaton (PS)
transformation to the $LS$ partial production cross
sections~\cite{per58a,zou26b}, yielding
$\sigma[J]=\hat J^2\sigma[L]/(\hat L^2\hat S^2)$.
The complete collinear multipole sum is therefore
{\small
\begin{align}
&\mathcal S^{\rm hybrid}[L,S,J,J_f]
\equiv
\sum_{\substack{k=0\\k\,{\rm even}}}a_k[L,S,J,J_f]
\nonumber\\[-2pt]
&\quad=
\sum_{\substack{k=0\\k\,{\rm even}}}
\alpha_k[J,J_f](-1)^{L+S+J+k}\hat L\hat J
{\begin{Bmatrix}L&J&S\\J&L&k\end{Bmatrix}}
\mathcal A_{k0}[L].
\label{eq:S_hybrid_def}
\end{align}
}%

Substitution of the $LS$ alignment of Eq.~\eqref{eq:calAk0L_def} and the $LSJ$ intrinsic anisotropy of Eq.~\eqref{eq:alphakJJf_def}, followed by interchange of the multipole and channel sums, gives
{\small
\begin{align}
&\mathcal S^{\rm hybrid}[L,S,J,J_f]
=
\frac{\hat L^2\hat J^2}
{\sigma[L]\mathcal M_{\rm tot}^{LSJ}}
\sum_{M_L=-L}^{L}\sigma[L,|M_L|]
\nonumber\\[-2pt]
&\quad\times
\sum_{j,j',l,l'}
(-1)^{2J+S+J_f-M_L-\frac12+l-l'}
\hat l\hat l'\hat j\hat j'\,|\mathcal M_{lj}||\mathcal M_{l'j'}|
\nonumber\\[-2pt]
&\quad\times
\cos(\delta_{lj}-\delta_{l'j'})
\,\mathcal H_{ll'jj'}[L,S,J,J_f;M_L],
\end{align}
}%
where the entire $k$ dependence is contained in
{\small
\begin{align}
&\mathcal H_{ll'jj'}[L,S,J,J_f;M_L]
\equiv
\sum_{\substack{k=0\\k\,{\rm even}}}
(-1)^k\hat k^2
{\begin{pmatrix}L&L&k\\M_L&-M_L&0\end{pmatrix}}
\nonumber\\[-2pt]
&\quad\times{\begin{pmatrix}l&l'&k\\0&0&0\end{pmatrix}}
{\begin{Bmatrix}L&J&S\\J&L&k\end{Bmatrix}}
{\begin{Bmatrix}J&j&J_f\\j'&J&k\end{Bmatrix}}
{\begin{Bmatrix}l&j&\frac12\\j'&l'&k\end{Bmatrix}} .
\end{align}
}%
As in the preceding $LS$ and $LSJ$ cases, the zero-projection $3j$ symbol eliminates odd $k$ contributions. The
$LS\rightarrow J$ projection requires recoupling through $M_J=M_L+M_S$, followed by contraction over the Auger-electron spin projection $s=\pm\frac12$. The resulting angular-momentum contraction, detailed in the SM, reduces the complete hybrid multipole sum to the coherent form
\begin{widetext}
{\small
\begin{align}
\mathcal S^{\rm hybrid}&[L,S,J,J_f]
=
\frac{\hat L^2\,\hat J^2}{2\sigma[L]\,\mathcal M_{\rm tot}^{LSJ}}
\sum_{M_L=-L}^{L}\sigma[L,|M_L|]
\sum_{M_S=-S}^{S}
{\setlength{\arraycolsep}{4pt}\begin{pmatrix}S&L&J\\M_S&M_L&-(M_L+M_S)\end{pmatrix}}^2
\nonumber\\[-2pt]
&\quad\times
\sum_{s=\pm\frac12}
\left|\sum_{l,j}(-1)^{l+(\frac32-s)(j-\frac12)}\hat j
|\mathcal M_{lj}|e^{i\delta_{lj}}
{\setlength{\arraycolsep}{5pt}\begin{pmatrix}J&j&J_f\\M_L+M_S&s&-(M_L+M_S+s)\end{pmatrix}}
\right|^2 .
\label{eq:S_hybrid_closed}
\end{align}
}%
Substitution of Eq.~\eqref{eq:S_hybrid_closed} for $\mathcal S^{\rm hybrid}[L,S,J,J_f]$ into Eq.~\eqref{eq:PRL_AAD_collinear_general}, followed by use of the PS total cross section $\sigma[J]$, gives 
{\small
\begin{align}
\lfrac{d\sigma_A^{\rm hybrid}}{d\Omega}&[J\rightarrow J_f](\theta_0)
=
\frac{\xi[J]}
{8\pi\,\mathcal M_{\rm tot}^{LSJ}}\,\frac{\hat J^4}{\hat S^2}
\sum_{M_L=-L}^{L}\sigma[L,|M_L|]
\sum_{M_S=-S}^{S}
{\setlength{\arraycolsep}{4pt}\begin{pmatrix}S&L&J\\M_S&M_L&-(M_L+M_S)\end{pmatrix}}^2
\nonumber\\[-2pt]
&\quad\times
\sum_{s=\pm\frac12}
\left|\sum_{l,j}(-1)^{l+(\frac32-s)(j-\frac12)}\hat j
|\mathcal M_{lj}|e^{i\delta_{lj}}
{\setlength{\arraycolsep}{5pt}\begin{pmatrix}J&j&J_f\\M_L+M_S&s&-(M_L+M_S+s)\end{pmatrix}}
\right|^2 .
\label{eq:comparison_SDCS_hybrid}
\end{align}
}%
\end{widetext}
Eqs.~\eqref{eq:AAD_LS_zerodgrs_contracted_modulus2}, \eqref{eq:AAD_LSJ_zerodgrs_singleQ_explicit}, and \eqref{eq:comparison_SDCS_hybrid} constitute our principal results: compact analytical expressions for the collinear Auger SDCSs in $LS$, $LSJ$, and hybrid $LS/LSJ$ coupling, in terms of magnetic-substate-resolved production cross sections and coherently interfering Auger amplitudes. Together, they establish an exact sum-rule check on computed $a_k$. The filtering restrictions and dynamics-independent limits below follow from these expressions.

\paragraph*{Collinear SDCSs: filtering rules and limiting cases.}%
The closed collinear SDCSs derived above impose exact restrictions on the magnetic substates that can contribute to zero-degree Auger emission.
In pure $LS$ coupling, the $3j$ symbol in Eq.~\eqref{eq:AAD_LS_zerodgrs_contracted_modulus2} vanishes whenever $|M_L|>L_f$, giving $d\sigma_A/d\Omega[L,M_L\!\rightarrow\!L_f](\theta_0)=0$.\phantomsection\label{eq:LS_general_collinear_selection}
The resulting magnetic-substate selectivity is therefore
{
\begin{align}
|M_L|\leq\min(L,L_f),
\label{eq:LS_ML_selectivity}
\end{align}}%
where the bound $L$ follows from $|M_L|\leq L$.

In $LSJ$ coupling, the $3j$ symbols in Eq.~\eqref{eq:AAD_LSJ_zerodgrs_singleQ_explicit}, combined with the reflection symmetry $\sigma[J,M_J]=\sigma[J,-M_J]$, require at least one of $|M_J\pm\frac12|\leq J_f$, giving $d\sigma_A/d\Omega[J,M_J\!\rightarrow\!J_f](\theta_0)=0$ whenever $|M_J|>J_f+\frac12$.\phantomsection\label{eq:LSJ_general_filter}
The corresponding magnetic-substate selectivity is
{
\begin{align}
|M_J|\leq\min\!\left(J,J_f+\tfrac12\right),
\label{eq:LSJ_MJ_selectivity}
\end{align}}%
where the bound $J$ follows from $|M_J|\leq J$.

Finally, in the hybrid description the decay $3j$ symbol in Eq.~\eqref{eq:comparison_SDCS_hybrid} can be nonzero only if $|M_L+M_S+s|\leq J_f$. Since $|M_S|\leq S$ and $|s|=\frac12$, we have $d\sigma_A^{\rm hybrid}/d\Omega[L,M_L\!\rightarrow\!J,J_f](\theta_0)=0$ whenever $|M_L|>S+J_f+\frac12$.\phantomsection\label{eq:hybrid_filter_ML_cutoff_general}
resulting in
{
\begin{align}
|M_L|\leq\min\!\left(L,S+J_f+\tfrac12\right).
\label{eq:hybrid_ML_selectivity}
\end{align}}%
These exact restrictions identify the magnetic substates that can contribute to collinear observation, while the Auger amplitudes and their coherent interference determine the corresponding intensities. Particularly simple limits arise when the Auger dynamics cancels, relating the collinear SDCS directly to magnetic-substate-resolved production cross sections.

\paragraph*{Dynamics-free $LS$ limit: $L_f=0$.}

The most restrictive pure-$LS$ limit follows immediately from the general collinear SDCS, Eq.~\eqref{eq:AAD_LS_zerodgrs_contracted_modulus2}. For $L_f=0$, orbital angular-momentum conservation requires the unique Auger partial wave $l=L$, while the surviving decay $3j$ symbol requires $M_L=0$. Thus both the partial-wave and magnetic-substate sums collapse, and the general collinear SDCS reduces to
{\small\begin{align}
\lfrac{d\sigma_A}{d\Omega}[L\rightarrow L_f=0](\theta_0)
&=
\xi[L](2L+1)\,\frac{\sigma[L,M_L=0]}{4\pi}.
\label{eq:LS_Lf0_SDCS}
\end{align}}%
In this limit, the reduced Auger matrix element and its phase cancel from the collinear SDCS, which therefore directly measures the $M_L=0$ partial production cross section. The $L_f=0$ case thus provides an exact $M_L=0$ filter. The corresponding explicit $a_k[L,L_f=0]$ coefficients and their sums $\mathcal S$ are given in Table~\ref{tb:ak_LS_coupling} of the SM.

\paragraph*{Dynamics-free $LSJ$ limit: $J_f=0$.}
For $J_f=0$, the general $LSJ$ collinear SDCS, Eq.~\eqref{eq:AAD_LSJ_zerodgrs_singleQ_explicit}, requires $j=J$ and $l=J\pm\frac12$. Parity conservation selects a single orbital partial wave, so the reduced Auger matrix element and its phase cancel~\cite{cle74a,loh09a}. The decay $3j$ symbol restricts the contributing magnetic substates to $|M_J|=\frac12$, yielding
{\small\begin{align}
\lfrac{d\sigma_A}{d\Omega}[J\rightarrow J_f=0](\theta_0)
&=
\xi[J](2J+1)\,\frac{\sigma[J,|M_J|=\tfrac12]}{4\pi}.
\label{eq:LSJ_Jf0_SDCS}
\end{align}}
Thus the collinear SDCS directly probes the $|M_J|=\frac12$ partial production cross section, providing an exact magnetic-substate filter for $J>\frac12$. For $J=\frac12$, the same expression holds trivially. The corresponding explicit $a_k[J,J_f=0]$ coefficients and their sums $\mathcal S^{LSJ}$ are given in Table~\ref{tb:ak_LSJ_coupling} of the SM.

\paragraph*{Dynamics-free hybrid limit: $J_f=0$.}

In hybrid $LS/LSJ$ coupling, $J_f=0$ again requires $j=J$ and, by parity conservation, a unique orbital partial wave $l$. The reduced Auger matrix element therefore cancels against $\mathcal{M}_{\mathrm{tot}}^{LSJ}$, but production remains resolved in the orbital magnetic substates $M_L$. Specializing the general hybrid SDCS, Eq.~\eqref{eq:comparison_SDCS_hybrid}, gives
{
\begin{align}
\lfrac{d\sigma_A^{\rm hybrid}}{d\Omega}[J&\rightarrow J_f=0](\theta_0)
=
\frac{\xi[J]}{8\pi}\,\frac{\hat J^4}{\hat S^2}
\sum_{M_L=-L}^{L}\sigma[L,|M_L|]\nonumber\\
&\quad\times
\sum_{s=\pm\frac12}
{\begin{pmatrix}
S&L&J\\
-(s+M_L)&M_L&s
\end{pmatrix}}^2 .
\label{eq:hybrid_Jf0_SDCS}
\end{align}}%
The $3j$ coefficient in Eq.~\eqref{eq:hybrid_Jf0_SDCS} requires $|-(s+M_L)|=|M_L+s|\leq S$, and hence\phantomsection\label{eq:hybrid_Jf0_filter}
$|M_L|\leq\min(L,S+\frac12)$, the $J_f=0$ specialization of Eq.~\eqref{eq:hybrid_ML_selectivity}.
The hybrid $J_f=0$ limit is therefore dynamics-free in the Auger decay, but, unlike the corresponding $LS$ and $LSJ$ limits, it generally retains a geometrically weighted combination of orbital partial production cross sections rather than isolating a single magnetic-substate $M_L$ contribution.

For $S=\frac12$ and $J=L+\frac12$, only $M_L=0$ and $|M_L|=1$ survive, with normalized relative geometrical weights $(L+1)/(2L+1)$ and $L/(2L+1)$, respectively. Equation~\eqref{eq:hybrid_Jf0_SDCS} then reduces to
{\small
\begin{align}
&\lfrac{d\sigma_A^{\rm hybrid}}{d\Omega}
[J=(L+\tfrac12)\rightarrow J_f=0](\theta_0)
=\frac{\xi[J]}{4\pi}(L+1)\label{eq:hybrid_Jf0_Shalf_JLplus_SDCS}\\
&\quad\times\left[
\left(\frac{L+1}{2L+1}\right)\sigma[L,M_L=0]
+\left(\frac{L}{2L+1}\right)\sigma[L,|M_L|=1]
\right].\nonumber
\end{align}
}%
The $a_k[L,S=\frac12,J=(L+\frac12),J_f=0]$ coefficients and their complete sums are given in Table~\ref{tb:ak_hybrid_coupling} of the SM.

\begin{figure*}[t]
\centering
\includegraphics[width=0.31\textwidth,trim=0 0 0 10,clip]{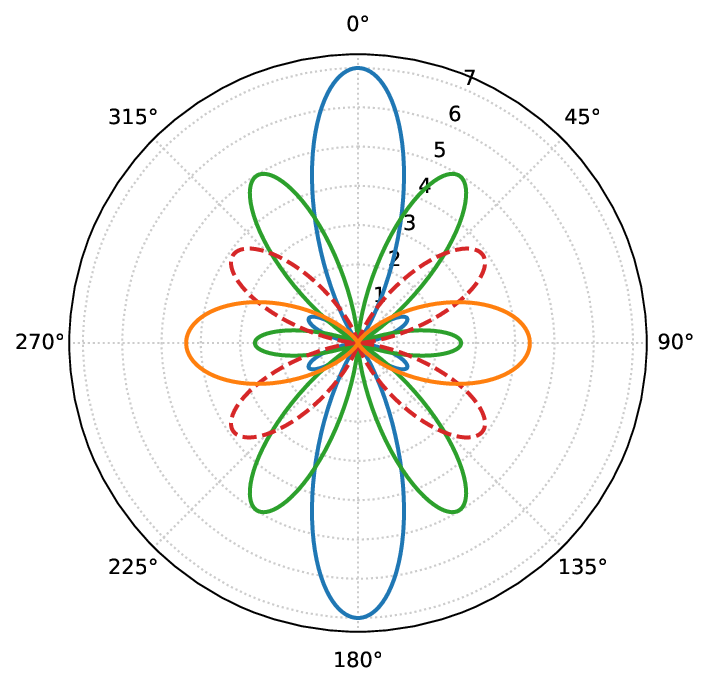}
\hfill
\hspace*{3mm}\includegraphics[width=0.31\textwidth,trim=0 0 0 10,clip]{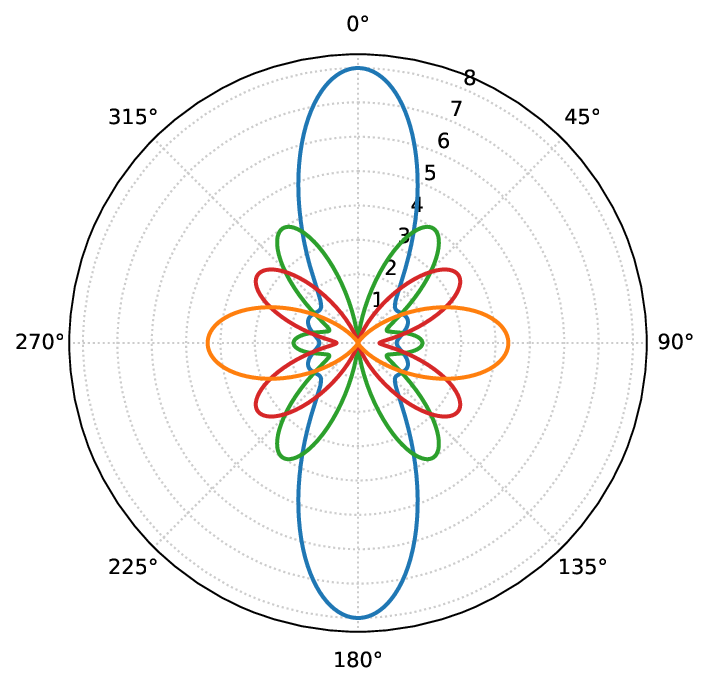}
\hfill
\hspace*{3mm}\includegraphics[width=0.31\textwidth,trim=0 0 0 10,clip]{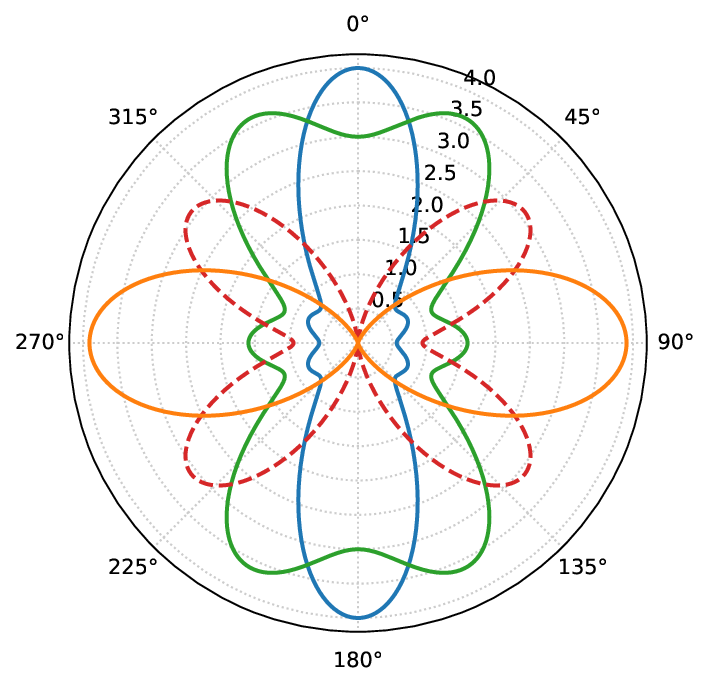}
\caption{Polar representations of the magnetic-substate-resolved geometrical angular distributions for $L=3$ in $LS$ coupling (left), $J=7/2$ in $LSJ$ coupling (middle), and $L=3$, $S=1/2$, $J=7/2$ in hybrid $LS/LSJ$ coupling (right). The blue, green, red, and orange curves correspond, respectively, to $|M_L|=0,1,2,3$ in the $LS$ and hybrid panels, and $|M_J|=1/2,3/2,5/2,7/2$ in the $LSJ$ panel. Each magnetic-substate sector is assigned unit partial production cross section, and the numbered radial grids indicate relative intensities. Dashed curves identify the sectors with an accidental zero of the rank-2 Legendre coefficient. The three panels use independent intensity scales; the nonzero collinear geometrical factors are $7$, $8$, and $(4,3)$, respectively. The corresponding Cartesian angular distributions are shown in Fig.~\ref{fig:comparison_cartesian_L3_J72} of the SM. The plotting code used to generate these panels was prepared with assistance from ChatGPT (OpenAI) and independently verified by the author.}
\label{fig:comparison_polar_L3_J72}
\end{figure*}

The three filtering limits are compared in Fig.~\ref{fig:comparison_polar_L3_J72} through magnetic-substate-resolved geometrical angular distributions, with their construction given in the SM.

\paragraph*{Geometrical origin.}
The three collinear selectivity rules have a common geometrical origin: emission along the quantization axis requires the Auger electron to have zero orbital projection, $m=0$, since $Y_{lm}(\theta_0,\phi)\propto\delta_{m0}$~\cite{dev57a}. Conservation of magnetic projection then gives $M_L=M_{L_f}$ in $LS$ coupling, $M_J=M_{J_f}+m_s$ in $LSJ$ coupling, and $M_L+M_S=M_{J_f}+m_s$ in hybrid $LS/LSJ$ coupling, where $m_s=\pm\frac12$. The three filtering restrictions thus follow from the same collinear projection constraint.

Although the collinear condition $m=0$ is well known~\cite{dev57a,bad90b} and explains the three filtering restrictions, it does not determine the zero-degree SDCS. Our compact analytical expressions provide the quantitative connection between the allowed magnetic-substate production cross sections and the measured intensity. Geometry selects the contributing substates, while the angular coefficients and decay amplitudes determine their intensities. Additional zeros may arise from destructive interference or individual angular coefficients.

\paragraph*{Accidental zero.}
The $L=3$ ($F$-state) results in
Table~\ref{tb:ak_LS_coupling} reveal a subtle accidental zero: the
$\sigma[3,|M_L|=2]$ contribution to the rank-$2$ coefficient vanishes
because $\bigl(\begin{smallmatrix}3&3&2\\2&-2&0\end{smallmatrix}\bigr)=0$,
although all
angular-momentum and projection conditions are satisfied. Such zeros
are known mathematically~\cite{bie81a,pai20a}. The general rank-$2$
condition, $3M_L^2=L(L+1)$, follows from the corresponding $3j$
symbol~\cite[Table~2.4]{zar26a} and gives $L=3$, $|M_L|=2$ as its
first nontrivial integer solution (the next is $L=48$, $|M_L|=28$).
The same effect applies to alignment produced by photoexcitation or
photoionization and is implicit in the $L=3$ analysis of Ueda
\textit{et al.}~\cite{ued98a}, although not experimentally isolated.
Unlike the exact collinear filter, this zero affects only an individual
multipole coefficient: higher-rank contributions retain the $|M_L|=2$
population away from the beam axis [Fig.~\ref{fig:comparison_polar_L3_J72}
(left)]. Experimentally accessible $F$ states in ZAPS
measurements~\cite{zav99a} offer candidates for testing this
cancellation, provided the $|M_L|=2$ population can be independently
established and its absence from the rank-$2$ contribution demonstrated.
Observing such a cancellation would be an interesting experimental
challenge (see SM Sec.~\ref{sec:SM_accidental_zero}).

\paragraph*{Magnetic-substate filtering and experimental tests.}%
The collinear restrictions select the contributing magnetic-substate subspace, not necessarily a single substate.
The maximally restrictive pure-coupling limits, $L_f\!=\!0$ and $J_f\!=\!0$, isolate $\sigma[L,M_L\!=\!0]$ and $\sigma[J,|M_J|=\frac12]$, respectively.
In these limits, the normalized collinear angular factors
are independent of the Auger-decay dynamics, so absolute
zero-degree yields probe the selected production cross
sections through the Auger branching ratios and known
geometrical factors.

In the hybrid $LS/LSJ$ coupling, the $LS\rightarrow J$ projection
prevents isolation of a single orbital magnetic substate, even for
$J_f=0$. Instead, the zero-degree SDCS probes a weighted combination
of orbital production cross sections. For $S=\frac12$ and
$J=L+\frac12$, only $M_L=0$ and $|M_L|=1$ survive, with normalized
relative weights $(L+1)/(2L+1)$ and $L/(2L+1)$, respectively
[Fig.~\ref{fig:comparison_polar_L3_J72} (right)]. Interpreting such
a fine-structure-resolved measurement using the pure-$LS$ $M_L=0$
filter would therefore misidentify the production quantity being
measured. An experimental example with $S=\tfrac32$ is provided by the $1s2s2p\,{}^4\!P_J$
manifold populated via single electron capture to
$1s2s\,{}^3\!S$~\cite{zou26b}, where the hybrid SDCS,
Eq.~\eqref{eq:comparison_SDCS_hybrid}, substantially improves
agreement with experiment over the pure-$LS$ treatment.

A complementary test compares collinear SDCSs from
different decay branches of the same autoionizing state.
In $LS$ coupling, $L_f=0$ selects $M_L=0$, whereas
$L_f=1$ also admits $|M_L|=1$ contributions.
For pure $M_L=0$ production, as in quasifree RTE from
$L_0=0$ states, the SDCS ratio probes Auger decay
dynamics independently of the production cross section.
Promising candidates are the Be-like $1s2s2p^2\,^{3,1}\!D$
states~\cite{swe86a} and the triply excited Li-like
$2s2p^2\,^2\!D$ states~\cite{zam02a,zam03a,ben03a}.

\paragraph*{Scope and limitations.}
The present SDCSs assume isolated autoionizing resonances with
factorized production and decay~\cite{mehl80a}. For coherently overlapping
fine-structure resonances, off-diagonal $J,J'$ interference
can modify the measured intensity~\cite{kab94a} and invalidate
its interpretation as an incoherent sum of resonance
contributions. Nevertheless, each interfering decay amplitude
must obey the collinear condition $m=0$, so the geometrical
projection constraint remains valid.
Analogous compact SDCSs may exist in $jj$ coupling~\cite{eli04a} and
for coherently overlapping resonances~\cite{kab94a}.

\paragraph*{Conclusion.} The complete even-rank multipole series for collinear Auger emission collapses exactly to compact expressions for general $^{2S+1}L_J \to {}^{2S_f+1}{L_f}_{J_f}$ transitions in $LS$, $LSJ$, and hybrid $LS/LSJ$ coupling, establishing an exact sum-rule check on computed $a_k$. The $M_L=0$ filter in $LS$ coupling and the $|M_J|=\frac12$ filter in $LSJ$ coupling emerge as maximally restrictive limits for $L_f=0$ and $J_f=0$, respectively, whereas fine-structure-resolved hybrid decay generally retains a geometrically weighted combination of orbital magnetic substates. 
These compact expressions allow quantitative
comparisons with ZAPS measurements, while SDCS ratios
from competing decay branches offer complementary
diagnostics of magnetic-substate populations and
Auger decay dynamics.

\begin{acknowledgments}
\paragraph{Acknowledgments.} The author thanks Alain Dubois, Manolis Benis, Stefanos Nanos and Peter Rakitzis,  for valuable discussions and constructive comments.
\end{acknowledgments}

\paragraph*{Data availability.}
No experimental data were generated or analyzed in this study.
All figures can be reproduced from the analytical expressions
and coefficient tables presented in the Letter and SM.

\paragraph*{Conflicts of Interest.}
The author declares no conflict of interest.

\paragraph*{AI Use Disclosure.}
ChatGPT (OpenAI; multiple model versions, including GPT-5.6 Sol during
the final stages of manuscript preparation; earlier versions were not
consistently recorded) was used to assist with checking algebraic steps,
equations, and angular-momentum calculations involving Wigner symbols;
preparing and checking tables; generating plotting code and figures; and
editing the English. Claude Sonnet 4.6 and Claude Opus 5.5 (Anthropic)
were used independently to cross-check calculations and the final
scientific results. The scientific formulation, physical interpretation,
analytical results, and conclusions were determined by the author. The
author directed the use of these tools, independently checked the
equations and calculations, verified all tabulated and graphical results,
reviewed and revised AI-assisted text, and takes full responsibility for
the accuracy and content of the manuscript.

%

\clearpage
\onecolumngrid
\setcounter{secnumdepth}{2}
\setcounter{section}{0}
\setcounter{subsection}{0}
\setcounter{equation}{0}
\setcounter{figure}{0}
\renewcommand{\thefigure}{S\arabic{figure}}
\renewcommand{\theHfigure}{SM.\arabic{figure}}
\renewcommand{\thesection}{\Roman{section}}
\renewcommand{\thesubsection}{\Alph{subsection}}
\renewcommand{\theequation}{S\arabic{equation}}
\renewcommand{\theHequation}{SM.\arabic{equation}} 

\begin{center}
{\large\bfseries Supplemental Material for\\[4pt]
Multipole Collapse to Closed-Form Collinear Auger Cross Sections\\ in $LS$, $LSJ$, and Hybrid $LS/LSJ$ Coupling}\\[12pt]
T.~J.~M. Zouros\\[3pt]
Department of Physics, University of Crete, GR-70013 Heraklion, Greece
\end{center}
\vspace{1em}

This SM provides the detailed angular-momentum reductions
by which the complete collinear multipole sums
$\mathcal S^{LS}$, $\mathcal S^{LSJ}$, and
$\mathcal S^{\rm hybrid}$ are evaluated in closed form
in Eqs.~\eqref{eq:S_LS_closed}, \eqref{eq:S_LSJ_closed}, and \eqref{eq:S_hybrid_closed} of the main text.
Sections~\ref{SM:sec_LS_contraction}--\ref{SM:sec_hybrid_contraction} derive these contractions in
$LS$, $LSJ$, and hybrid $LS/LSJ$ coupling, respectively.
Section~\ref{SM:sec_anisotropy_coefficients_tables} collects explicit anisotropy coefficients
and their multipole sums, while Sec.~\ref{sec:SM_accidental_zero} examines an
accidental zero of a rank-2 Wigner $3j$ symbol.
Section~\ref{SM:sec_AADs} presents the magnetic-substate-resolved
geometrical angular distributions and their collinear
limits. Finally, Sec.~\ref{SM:sec_contraction_identities} collects the three
angular-momentum contraction identities in order of
increasing numbers of $6j$ symbols.

Throughout, $\hat x\equiv\sqrt{2x+1}$, and we retain
the notation of the main text. Parity conservation requires any two orbital Auger partial waves
$l$ and $l'$ to have the same parity.

The derivations make use of standard properties of Wigner $3j$
and $6j$ symbols~\cite[Chapter~2]{zar26a}, including permutation and
sign-reversal symmetries of the $3j$ symbols, the selection rule
requiring $l+l'+k$ to be even for the all-zero symbol
$\bigl(\begin{smallmatrix}l&l'&k\\0&0&0\end{smallmatrix}\bigr)$,
and the permutation symmetries of the $6j$ symbols used in
applying the contraction identities.

\section{$LS$ contraction}
\label{SM:sec_LS_contraction}
After factorizing the anisotropy coefficient into the orbital alignment and intrinsic Auger anisotropy and interchanging the multipole and partial-wave sums, the complete $LS$ multipole sum, Eq.~\eqref{eq:S_LS_def} of the main text, can be written as
{%
\begin{align}
\mathcal S^{LS}[L,L_f]
&=\frac{\hat L^2}{\sigma[L]\mathcal M_{\rm tot}^{LS}}
\sum_{M_L=-L}^{L}(-1)^{L_f-M_L}\sigma[L,|M_L|]
\sum_{l,l'}\hat l\hat l'|\mathcal M_l||\mathcal M_{l'}|\cos(\delta_l-\delta_{l'})\,\mathcal K_{ll'}[L,L_f;M_L].
\label{eq:SM_LS_start}
\end{align}
}%
Here $\mathcal M_l=|\mathcal M_l|e^{i\delta_l}$ and $\mathcal M_{\rm tot}^{LS}=\sum_l|\mathcal M_l|^2$. The entire multipole dependence is contained in the geometrical quantity
{%
\begin{align}
\mathcal K_{ll'}[L,L_f;M_L]
&\equiv\sum_k\hat k^2
{\begin{pmatrix}L&L&k\\M_L&-M_L&0\end{pmatrix}}
{\begin{pmatrix}l&l'&k\\0&0&0\end{pmatrix}}
{\begin{Bmatrix}L&l&L_f\\l'&L&k\end{Bmatrix}} .
\label{eq:SM_Kllp_def}
\end{align}
}%
The all-zero $3j$ symbol requires $l+l'+k$ to be even. Since $l$ and $l'$ have the same parity, only even $k$ contribute, so the unrestricted sum in Eq.~\eqref{eq:SM_Kllp_def} is equivalent to the physical even-$k$ sum.

We use the standard $3j$--$3j$--$6j$ contraction~\cite[Eq.~(2.61)]{zar26a} in the form
{\small
\begin{align}
&\sum_{j_6}\hat j_6^2(-1)^{j_1+j_2-j_3+j_4+j_5+j_6-m_1-m_4}
{\begin{pmatrix}j_5&j_1&j_6\\m_5&m_1&m_6\end{pmatrix}}
{\begin{pmatrix}j_2&j_4&j_6\\m_2&m_4&-m_6\end{pmatrix}}
{\begin{Bmatrix}j_1&j_2&j_3\\j_4&j_5&j_6\end{Bmatrix}}
=
{\begin{pmatrix}j_1&j_2&j_3\\m_1&m_2&-m_3\end{pmatrix}}
{\begin{pmatrix}j_4&j_5&j_3\\m_4&m_5&m_3\end{pmatrix}} .
\label{eq:SM_3j3j6j_identity}
\end{align}
}%
For Eq.~\eqref{eq:SM_Kllp_def} the mapping is
{%
\begin{align}
(j_1,j_2,j_3,j_4,j_5,j_6)&=(L,l,L_f,l',L,k),\qquad
(m_1,m_2,m_3,m_4,m_5,m_6)=(-M_L,0,-M_L,0,M_L,0).
\label{eq:SM_LS_mapping}
\end{align}
}%
The phase exponent on the left-hand side of Eq.~\eqref{eq:SM_3j3j6j_identity} becomes
{%
\begin{align}
2L+l+l'+k-L_f+M_L.
\label{eq:SM_LS_phase_exponent}
\end{align}
}%
Because $2L$ and $l+l'+k$ are even, this phase reduces to $(-1)^{L_f+M_L}$. The contraction therefore gives
{%
\begin{align}
(-1)^{L_f+M_L}\mathcal K_{ll'}
&=
{\begin{pmatrix}L&l&L_f\\-M_L&0&M_L\end{pmatrix}}
{\begin{pmatrix}l'&L&L_f\\0&M_L&-M_L\end{pmatrix}} .
\label{eq:SM_LS_contracted_raw}
\end{align}
}%
Using the permutation and sign-reversal symmetries of the $3j$ symbols, together with the equal parity of $l$ and $l'$, puts both factors in the same ordering and yields
{%
\begin{align}
\boxed{\mathcal K_{ll'}[L,L_f;M_L]
=(-1)^{L_f+M_L}
{\begin{pmatrix}L&l&L_f\\M_L&0&-M_L\end{pmatrix}}
{\begin{pmatrix}L&l'&L_f\\M_L&0&-M_L\end{pmatrix}} .}
\label{eq:SM_LS_contraction}
\end{align}
}%
Substitution into the rearranged multipole sum cancels the external phase. The remaining real double partial-wave sum is
{%
\begin{align}
\sum_{l,l'}\hat l\hat l'|\mathcal M_l||\mathcal M_{l'}|
\cos(\delta_l-\delta_{l'})
{\begin{pmatrix}L&l&L_f\\M_L&0&-M_L\end{pmatrix}}
{\begin{pmatrix}L&l'&L_f\\M_L&0&-M_L\end{pmatrix}}
=
\left|\sum_l\hat l|\mathcal M_l|e^{i\delta_l}
{\begin{pmatrix}L&l&L_f\\M_L&0&-M_L\end{pmatrix}}\right|^2,
\label{eq:SM_LS_modulus}
\end{align}
}%
Substitution of Eq.~\eqref{eq:SM_LS_modulus} therefore gives
{%
\begin{align}
\mathcal S^{LS}[L,L_f]
&=\frac{\hat L^2}{\sigma[L]\mathcal M_{\rm tot}^{LS}}
\sum_{M_L=-L}^{L}\sigma[L,|M_L|]
\left|\sum_l\hat l|\mathcal M_l|e^{i\delta_l}
{\begin{pmatrix}L&l&L_f\\M_L&0&-M_L\end{pmatrix}}\right|^2 .
\label{eq:SM_S_LS_closed}
\end{align}
}%
This is the closed multipole sum given in Eq.~\eqref{eq:S_LS_closed} of the main text.

\section{$LSJ$ contraction}
\label{SM:sec_LSJ_contraction}
After factorizing the $LSJ$ anisotropy coefficient and interchanging the multipole and continuum-channel sums, the complete $LSJ$ multipole sum, Eq.~\eqref{eq:S_LSJ_def} of the main text, becomes
{%
\begin{align}
\mathcal S^{LSJ}[J,J_f]
&=\frac{\hat J^2}{\sigma[J]\mathcal M_{\rm tot}^{LSJ}}
\!\!\!\!\sum_{M_J=-J}^{J}\!\!\!\!\!(-1)^{\frac12-J_f-M_J}\sigma[J,|M_J|]
\!\!\!\!\!\sum_{j,j',l,l'}\!\!\!\hat j\hat j'(-1)^{l-l'}|\mathcal M_{lj}||\mathcal M_{l'j'}|\cos(\delta_{lj}-\delta_{l'j'})\,\mathcal C_{ll'jj'}[J,J_f;M_J].
\label{eq:SM_LSJ_start}
\end{align}
}%
Here $\mathcal M_{lj}=|\mathcal M_{lj}|e^{i\delta_{lj}}$ and $\mathcal M_{\rm tot}^{LSJ}=\sum_{l,j}|\mathcal M_{lj}|^2$. The entire multipole dependence is contained in the geometrical kernel [Eq.~\eqref{eq:Cllpjjp_LSJ_def} of the main text]
{
\begin{align}
\mathcal C_{ll'jj'}[J,J_f;M_J]
\equiv \hat l\,\hat l'\sum_k\hat k^2
{\begin{pmatrix}J&J&k\\M_J&-M_J&0\end{pmatrix}}
{\begin{pmatrix}l&l'&k\\0&0&0\end{pmatrix}}
{\begin{Bmatrix}J&j&J_f\\j'&J&k\end{Bmatrix}}
{\begin{Bmatrix}l&j&\frac12\\j'&l'&k\end{Bmatrix}} .
\label{eq:SM_C_def}
\end{align}
}%
Because the emitted electron has spin $\frac12$, its orbital and total angular momenta are not independent: for each orbital partial wave $l$, the allowed values are $j=l\pm\frac12$, and similarly $j'=l'\pm\frac12$. The lower branch is present only for $l\geq1$ (or $l'\geq1$), so that $l=0$ implies $j=\frac12$ and $l'=0$ implies $j'=\frac12$. These spin-orbit coupling restrictions are implicit in every $(l,j)$ and $(l',j')$ channel sum below. The all-zero orbital $3j$ symbol again removes odd $k$ for a parity-conserving transition.

For precisely these spin-$\frac12$-coupled pairs, we use the following reduction given in de Shalit and Talmi~\cite[Appendix, p.~519]{des63a} for the orbital factor:
{%
\begin{align}
\hat l\,\hat l'
{\begin{pmatrix}l&l'&k\\0&0&0\end{pmatrix}}
{\begin{Bmatrix}l&j&\frac12\\j'&l'&k\end{Bmatrix}}
&=-
{\begin{pmatrix}j&j'&k\\\frac12&-\frac12&0\end{pmatrix}}
\delta_{k,\mathrm{even}} .
\label{eq:SM_spinhalf_reduction}
\end{align}
}%
Consequently,
{\small
\begin{align}
\mathcal C_{ll'jj'}
&=-\sum_k\hat k^2
{\begin{pmatrix}J&J&k\\M_J&-M_J&0\end{pmatrix}}
{\begin{pmatrix}j&j'&k\\\frac12&-\frac12&0\end{pmatrix}}
{\begin{Bmatrix}J&j&J_f\\j'&J&k\end{Bmatrix}}
\delta_{k,\mathrm{even}} .
\label{eq:SM_C_even}
\end{align}
}%
We now write
{%
\begin{align}
\delta_{k,\mathrm{even}}=\frac{1+(-1)^k}{2}.
\label{eq:SM_even_projector}
\end{align}
}%
Equation~\eqref{eq:SM_C_even} therefore separates into two unrestricted $3j$--$3j$--$6j$ contractions, each of the form in Eq.~\eqref{eq:SM_3j3j6j_identity}. Evaluating the two contractions and using the permutation and sign-reversal symmetries of the resulting $3j$ symbols gives the closed result
{
\begin{align}
\boxed{\mathcal C_{ll'jj'}[J,J_f;M_J]
=\frac12\sum_{s=\pm\frac12}
(-1)^{J_f+M_J-\frac12+(j-j')(\frac32-s)}
{\begin{pmatrix}J&j&J_f\\M_J&s&-(M_J+s)\end{pmatrix}}
{\begin{pmatrix}J&j'&J_f\\M_J&s&-(M_J+s)\end{pmatrix}} .}
\label{eq:SM_C_closed}
\end{align}
}%
This is the closed form of the $3j$--$3j$--$6j$--$6j$ contraction used in obtaining Eq.~\eqref{eq:S_LSJ_closed} of the main text.

For each $s$, the channel-dependent phase in the multipole sum separates between the two continuum amplitudes. After using the symmetry $\sigma[J,M_J]=\sigma[J,-M_J]$, the $s=\pm\frac12$ contributions are equal under $M_J\rightarrow-M_J$. One may therefore retain the $s=+\frac12$ term and absorb the factor of two, giving the coherent amplitude
{%
\begin{align}
\mathcal Q[J,J_f;M_J]
&\equiv
\sum_{l,j}(-1)^{l+j+\frac12}\hat j|\mathcal M_{lj}|e^{i\delta_{lj}}
{\begin{pmatrix}J&j&J_f\\M_J&\frac12&-(M_J+\frac12)\end{pmatrix}} .
\label{eq:SM_Q}
\end{align}
}%
The complete $LSJ$ multipole sum is therefore
{%
\begin{align}
\mathcal S^{LSJ}[J,J_f]
&=\frac{\hat J^2}{\sigma[J]\mathcal M_{\rm tot}^{LSJ}}
\sum_{M_J=-J}^{J}\sigma[J,|M_J|]
\left|\mathcal Q[J,J_f;M_J]\right|^2 .
\label{eq:SM_S_LSJ_closed}
\end{align}
}%
Then, inserting Eq.~\eqref{eq:SM_Q} gives Eq.~\eqref{eq:S_LSJ_closed} of the main text.

\section{Hybrid $LS/LSJ$ contraction}
\label{SM:sec_hybrid_contraction}
The hybrid treatment contains one additional recoupling because the production alignment is specified in $L$ space and projected onto a resolved $J$, while the Auger decay is described in $LSJ$ coupling. The projected alignment is [Eq.~\eqref{eq:hybrid_projected_alignment} of the main text]
{%
\begin{align}
\mathcal A_{k0}^{\rm proj}[L,S,J]
&=(-1)^{L+S+J+k}\hat L\hat J
{\begin{Bmatrix}L&J&S\\J&L&k\end{Bmatrix}}\mathcal A_{k0}[L].
\label{eq:SM_projected_alignment}
\end{align}
}%
Together with the $LSJ$ intrinsic anisotropy $\alpha_k[J,J_f]$, this gives the complete hybrid multipole sum, Eq.~\eqref{eq:S_hybrid_def} of the main text,
{%
\begin{align}
\mathcal S^{\rm hybrid}[L,S,J,J_f]
&=\sum_{\substack{k=0\\k\,\mathrm{even}}}
\alpha_k[J,J_f](-1)^{L+S+J+k}\hat L\hat J
{\begin{Bmatrix}L&J&S\\J&L&k\end{Bmatrix}}
\mathcal A_{k0}[L].
\label{eq:SM_hybrid_projected_AAD}
\end{align}
}%

Substituting the explicit $LS$ alignment of Eq.~\eqref{eq:calAk0L_def} and the $LSJ$ intrinsic anisotropy of Eq.~\eqref{eq:alphakJJf_def}, and interchanging the multipole and continuum-channel sums, gives
{\small
\begin{align}
\mathcal S^{\rm hybrid}[L,S,J,J_f]
&=
\frac{\hat L^2\hat J^2}
{\sigma[L]\mathcal M_{\rm tot}^{LSJ}}
\!\!\!\!\!\!\sum_{M_L=-L}^{L}\!\!\!\!\!\!\sigma[L,|M_L|]
\!\!\!\!\sum_{j,j',l,l'}\!\!
(-1)^{2J+S+J_f-M_L-\frac12+l-l'}
\hat l\hat l'\hat j\hat j'
|\mathcal M_{lj}||\mathcal M_{l'j'}|
\cos(\delta_{lj}\!-\!\delta_{l'j'})
\,\mathcal H_{ll'jj'}[L,S,J,J_f;M_L],
\label{eq:SM_hybrid_expanded}
\end{align}
}%
where the entire $k$ dependence has been collected into the purely geometrical factor
{
\begin{align}
\mathcal H_{ll'jj'}&[L,S,J,J_f;M_L]
\equiv
\sum_{\substack{k=0\\k\,\mathrm{even}}}
(-1)^k\hat k^2
{\begin{pmatrix}L&L&k\\M_L&-M_L&0\end{pmatrix}}
{\begin{pmatrix}l&l'&k\\0&0&0\end{pmatrix}}
{\begin{Bmatrix}L&J&S\\J&L&k\end{Bmatrix}}
{\begin{Bmatrix}J&j&J_f\\j'&J&k\end{Bmatrix}}
{\begin{Bmatrix}l&j&\frac12\\j'&l'&k\end{Bmatrix}} .
\label{eq:SM_H_def}
\end{align}
}%

The first step is to recouple the $L$-space $3j$ symbol with the projection $6j$ symbol. Writing $M_J=M_L+M_S$, the standard $3j$--$3j$--$6j$ contraction~\cite[Eq.~(2.61)]{zar26a} gives
{\small
\begin{align}
&(-1)^k
{\begin{pmatrix}L&L&k\\M_L&-M_L&0\end{pmatrix}}
{\begin{Bmatrix}L&J&S\\J&L&k\end{Bmatrix}}
=
(-1)^{S+J-M_L}\!\!\!\!\!
\sum_{M_S=-S}^{S}\!\!\!\!\!
(-1)^{J-M_L-M_S}
{\begin{pmatrix}J&J&k\\M_L+M_S&-(M_L+M_S)&0\end{pmatrix}}
{\begin{pmatrix}S&L&J\\M_S&M_L&-(M_L+M_S)\end{pmatrix}}^2 .
\label{eq:SM_LJ_recoupling}
\end{align}
}%

Substituting Eq.~\eqref{eq:SM_LJ_recoupling} into
Eq.~\eqref{eq:SM_H_def} leaves, for each $M_S$, precisely the
$LSJ$ kernel of Eq.~\eqref{eq:SM_C_def}, with
$M_J=M_L+M_S$. Since that kernel contains the orbital prefactor
$\hat l\hat l'$, the corresponding hybrid contraction is
{%
\begin{align}
\hat l\hat l'\mathcal H_{ll'jj'}
&=
\sum_{M_S=-S}^{S}
(-1)^{S+2J-2M_L-M_S}
{\begin{pmatrix}S&L&J\\M_S&M_L&-(M_L+M_S)\end{pmatrix}}^2
\mathcal C_{ll'jj'}[J,J_f;M_L+M_S].
\label{eq:SM_H_as_LSJ_kernel}
\end{align}
}%
Inserting Eq.~\eqref{eq:SM_C_closed} and using
$M_J=M_L+M_S$ gives
{%
\begin{align}
\boxed{
\begin{aligned}
\hat l\hat l'\mathcal H_{ll'jj'}
&=\frac{(-1)^{J_f+M_L-S-\frac12}}{2}
\sum_{M_S=-S}^{S}
{\begin{pmatrix}S&L&J\\M_S&M_L&-(M_L+M_S)\end{pmatrix}}^2
\\[-2pt]
&\quad\times
\sum_{s=\pm\frac12}
(-1)^{(j-j')(\frac32-s)}
{\begin{pmatrix}J&j&J_f\\M_L+M_S&s&-(M_L+M_S+s)\end{pmatrix}}
{\begin{pmatrix}J&j'&J_f\\M_L+M_S&s&-(M_L+M_S+s)\end{pmatrix}} .
\end{aligned}}
\label{eq:SM_H_closed}
\end{align}
}%

We now substitute Eq.~\eqref{eq:SM_H_closed} into the expanded hybrid multipole sum above. The product of its channel-independent phase with the external phase is
{%
\begin{align}
(-1)^{2J+S+J_f-M_L-\frac12}
(-1)^{J_f+M_L-S-\frac12}=1,
\label{eq:SM_hybrid_phase_cancellation}
\end{align}
}%
where the exponent in the product is $2(J+J_f)-1$, which is even for an Auger transition because $J$ and $J_f$ differ by the half-integer angular momentum $j$ of the emitted electron. Thus only the channel-dependent phase remains:
{%
\begin{align}
(-1)^{l-l'+(j-j')(\frac32-s)}
&=(-1)^{l+(\frac32-s)(j-\frac12)}
(-1)^{l'+(\frac32-s)(j'-\frac12)} .
\label{eq:SM_hybrid_phase}
\end{align}
}%
This phase factorizes between the two continuum amplitudes. Consequently, for each $M_L$, $M_S$, and $s$, the double $(l,j),(l',j')$ sum combines into a coherent modulus square, yielding
{%
\begin{align}
\mathcal S^{\rm hybrid}[L,S,J,J_f]
&=\frac{\hat L^2\hat J^2}
{2\sigma[L]\mathcal M_{\rm tot}^{LSJ}}
\sum_{M_L=-L}^{L}\sigma[L,|M_L|]
\sum_{M_S=-S}^{S}
{\begin{pmatrix}S&L&J\\M_S&M_L&-(M_L+M_S)\end{pmatrix}}^2
\nonumber\\[-2pt]
&\quad\times
\sum_{s=\pm\frac12}
\left|
\sum_{l,j}
(-1)^{l+(\frac32-s)(j-\frac12)}
\hat j|\mathcal M_{lj}|e^{i\delta_{lj}}
{\begin{pmatrix}J&j&J_f\\M_L+M_S&s&-(M_L+M_S+s)\end{pmatrix}}
\right|^2 .
\label{eq:SM_S_hybrid_closed}
\end{align}
}%
This is the closed hybrid multipole sum given in Eq.~\eqref{eq:S_hybrid_closed} of the main text.
\vfill\newpage

\section{Explicit anisotropy-coefficient results}
\label{SM:sec_anisotropy_coefficients_tables}
For reference, the explicit $LS$ and $LSJ$ anisotropy coefficients and the corresponding hybrid results are collected in Tables~\ref{tb:ak_LS_coupling}--\ref{tb:ak_hybrid_coupling}.

\begin{table}[H]
    \centering
    \caption{Total anisotropy coefficients $a_k[L,L_f=0]$ in $LS$ coupling, obtained by specializing Eqs.~\eqref{eq:calAk0L_def} and \eqref{eq:alphakLLf3j_def} to $L_f=0$, together with their complete multipole sums $\mathcal S^{LS}[L,L_f=0]$ defined in Eq.~\eqref{eq:S_LS_def}. The level cross sections are $\sigma[L]=\sum_{M_L=-L}^{L}\sigma[L,|M_L|]$. The results for $L=1$ and $2$ were previously reported in Table~I of Mehlhorn and Taulbjerg~\cite{mehl80a}. For $L=3$, the absence of $\sigma[3,|M_L|=2]$ from $a_2[L=3,L_f=0]$ is a consequence of the accidental zero of the corresponding $3j$ symbol, ${\begin{pmatrix}3&3&2\\2&-2&0\end{pmatrix}}=0$ (see Sec.~\ref{sec:SM_accidental_zero}).}
    \label{tb:ak_LS_coupling}
\renewcommand{\arraystretch}{2.2} 
\setlength{\tabcolsep}{12pt}      
\begin{tabular}{c | @{\hspace{15pt}}c@{\hspace{15pt}} | l | c} 
\hline\hline
        $L$ & $k$ & \multicolumn{1}{c|}{$a_k[L,L_f=0]$} & $\mathcal S^{LS}[L,L_f=0]$ \\
\hline
        0 & 0 & $\,\,1$ & $\dfrac{\sigma[0,0]}{\sigma[0]}=1$ \\
\hline
        1 & 0 & $\,\,1$ & \multirow{2}{*}{$3\,\dfrac{\sigma[1,0]}{\sigma[1]}$} \\
          & 2 & $\,\,\,2 \left[ \dfrac{\sigma[1,0] - \sigma[1,|1|]}{\sigma[1]} \right]$ & \\
\hline
        2 & 0 & $\,\,1$ & \multirow{3}{*}{$5\,\dfrac{\sigma[2,0]}{\sigma[2]}$} \\
          & 2 & $\dfrac{10}{7} \left[ \dfrac{\sigma[2,0] + \sigma[2,|1|] - 2\sigma[2,|2|]}{\sigma[2]} \right]$ & \\
          & 4 & $\,\,\,\dfrac{6}{7} \left[ \dfrac{3\sigma[2,0] - 4\sigma[2,|1|] + \sigma[2,|2|]}{\sigma[2]} \right]$ & \\
\hline
        3 & 0 & $\,\,1$ & \multirow{4}{*}{$7\,\dfrac{\sigma[3,0]}{\sigma[3]}$} \\
          & 2 & $\,\,\,\dfrac{2}{3} \left[ \dfrac{2\sigma[3,0] + 3\sigma[3,|1|] \phantom{+3\sigma[3,|2|]} - 5\sigma[3,|3|]}{\sigma[3]} \right]$ & \\
          & 4 & $\dfrac{6}{11} \left[ \dfrac{3\sigma[3,0] + \sigma[3,|1|] - 7\sigma[3,|2|] + 3\sigma[3,|3|]}{\sigma[3]} \right]$ & \\
          & 6 & $\dfrac{10}{33} \left[ \dfrac{10\sigma[3,0] - 15\sigma[3,|1|] + 6\sigma[3,|2|] - \sigma[3,|3|]}{\sigma[3]} \right]$ & \\
\hline\hline
    \end{tabular}
\end{table}
\vfill\newpage
\begin{table}[H]
\centering
\caption{Total anisotropy coefficients $a_k[J,J_f=0]$ in $LSJ$ coupling, obtained by specializing Eqs.~\eqref{eq:calAk0J_def} and \eqref{eq:alphakJJf_def} to $J_f=0$, together with their complete multipole sums $\mathcal S^{LSJ}[J,J_f=0]$ defined in Eq.~\eqref{eq:S_LSJ_def}. The level cross sections are $\sigma[J]=\sum_{M_J=-J}^{J}\sigma[J,|M_J|]$. The results for $J=\frac32$ and $\frac52$ were previously reported by Cleff and Mehlhorn~\cite{cle74a}.}
\label{tb:ak_LSJ_coupling}
\renewcommand{\arraystretch}{2.2} 
\setlength{\tabcolsep}{12pt}      
\begin{tabular}{c | @{\hspace{15pt}}c@{\hspace{15pt}} | l | c} 
\hline\hline
$J$ & $k$ & $a_k[J, J_f=0]$ & $\mathcal S^{LSJ}[J,J_f=0]$ \\ \hline
$\frac12$ & $0$ & $1$ & $2 \, \dfrac{\sigma[\frac12, |\frac12|]}{\sigma[\frac12]}=1$ \\ \hline
$\frac32$ & $0$ & $1$ & \raisebox{-2.5ex}{$4 \, \dfrac{\sigma[\frac32, |\frac12|]}{\sigma[\frac32]}$} \\
          & $2$ & $2 \left[ \dfrac{\sigma[\frac32, |\frac12|] - \sigma[\frac32, |\frac32|]}{\sigma[\frac32]} \right]$ & \\ \hline
$\frac52$ & $0$ & $1$ & \\
          & $2$ & $\dfrac{4}{7} \left[ \dfrac{4\sigma[\frac52, |\frac12|] + \sigma[\frac52, |\frac32|] - 5\sigma[\frac52, |\frac52|]}{\sigma[\frac52]} \right]$ & \raisebox{0.0ex}{$6 \, \dfrac{\sigma[\frac52, |\frac12|]}{\sigma[\frac52]}$} \\
          & $4$ & $\dfrac{6}{7} \left[ \dfrac{2\sigma[\frac52, |\frac12|] - 3\sigma[\frac52, |\frac32|] + \sigma[\frac52, |\frac52|]}{\sigma[\frac52]} \right]$ & \\ \hline
$\frac72$ & $0$ & $1$ & \\
      & $2$ & $\dfrac{10}{21} \left[ \dfrac{5\sigma[\frac72, |\frac12|] + 3\sigma[\frac72, |\frac32|] - \sigma[\frac72, |\frac52|] - 7\sigma[\frac72, |\frac72|]}{\sigma[\frac72]} \right]$ & \\
      & $4$ & $\dfrac{18}{77} \left[ \dfrac{9\sigma[\frac72, |\frac12|] - 3\sigma[\frac72, |\frac32|] - 13\sigma[\frac72, |\frac52|] + 7\sigma[\frac72, |\frac72|]}{\sigma[\frac72]} \right]$ & \raisebox{0.5ex}{\quad$8 \, \dfrac{\sigma[\frac72, |\frac12|]}{\sigma[\frac72]}$\quad} \\
      & $6$ & $\dfrac{10}{33} \left[ \dfrac{5\sigma[\frac72, |\frac12|] - 9\sigma[\frac72, |\frac32|] + 5\sigma[\frac72, |\frac52|] - \sigma[\frac72, |\frac72|]}{\sigma[\frac72]} \right]$ & \\ \hline\hline
\end{tabular}
\end{table}

\begin{table}[H]
\centering
\caption{Total anisotropy coefficients $a_k[L,S=\frac12,J=L+\frac12,J_f=0]$
in hybrid $LS/LSJ$ coupling using Eq.~\eqref{eq:ak_hybrid} and their closed-form summation over all ranks $k\leq2L$.
The level cross sections are
$\sigma[L]=\sum_{M_L=-L}^{L}\sigma[L,|M_L|]$. The complete sum of the anisotropy coefficients satisfies
$\mathcal S^{hybrid}[L,S=\frac12,J=L+\frac12,J_f=0]\equiv\sum_{k\,{\rm even}}a_k[L,S=\frac12,J=L+\frac12,J_f=0]
=[(L+1)\sigma[L,M_L=0]+L\sigma[L,|M_L|=1]]/\sigma[L]$,
as obtained from Eqs.~\eqref{eq:PRL_AAD_collinear_general}, the PS total cross section $\sigma[J]$, and \eqref{eq:hybrid_Jf0_Shalf_JLplus_SDCS}.}
\label{tb:ak_hybrid_coupling}
\renewcommand{\arraystretch}{2.2}
\setlength{\tabcolsep}{12pt}
\begin{tabular}{c | c | @{\hspace{15pt}}c@{\hspace{15pt}} | l | c}
\hline\hline
$L$ & $J$ & $k$ & $a_k[L,\frac12,J,J_f=0]$ & $\mathcal S^{hybrid}[L,S=\frac12,J=L+\frac12,J_f=0]$\\ \hline
$0$ & $\frac12$ & $0$ & $\,\,\,1$ &
$\dfrac{\sigma[0,0]}{\sigma[0]}=1$ \\ \hline
$1$ & $\frac32$ & $0$ & $\,\,\,1$ &
\raisebox{-2.5ex}{$\dfrac{2\sigma[1,0]+\sigma[1,|1|]}{\sigma[1]}$} \\
    &            & $2$ &
$\phantom{\dfrac{25}{42}}\left[\dfrac{\sigma[1,0]-\sigma[1,|1|]}{\sigma[1]}\right]$ & \\ \hline
$2$ & $\frac52$ & $0$ & $\,\,\,1$ & \\
    &            & $2$ &
$\,\,\,\dfrac{8}{7}\left[\dfrac{\sigma[2,0]+\sigma[2,|1|]-2\sigma[2,|2|]}{\sigma[2]}\right]$ &
\raisebox{0.0ex}{$\dfrac{3\sigma[2,0]+2\sigma[2,|1|]}{\sigma[2]}$} \\
    &            & $4$ &
$\,\,\,\dfrac{2}{7}\left[\dfrac{3\sigma[2,0]-4\sigma[2,|1|]+\sigma[2,|2|]}{\sigma[2]}\right]$ & \\ \hline
$3$ & $\frac72$ & $0$ & $\,\,\,1$ & \\
    &            & $2$ &
$\dfrac{25}{42}\left[\dfrac{2\sigma[3,0]+3\sigma[3,|1|]\phantom{+\sigma[3,|2|]}-5\sigma[3,|3|]}{\sigma[3]}\right]$ & \\
    &            & $4$ &
$\dfrac{27}{77}\left[\dfrac{3\sigma[3,0]+\sigma[3,|1|]-7\sigma[3,|2|]+3\sigma[3,|3|]}{\sigma[3]}\right]$ &
\raisebox{0.5ex}{\quad$\dfrac{4\sigma[3,0]+3\sigma[3,|1|]}{\sigma[3]}$\quad} \\
    &            & $6$ &
$\dfrac{5}{66}\left[\dfrac{10\sigma[3,0]-15\sigma[3,|1|]+6\sigma[3,|2|]-\sigma[3,|3|]}{\sigma[3]}\right]$ & \\ \hline\hline
\end{tabular}
\end{table}

\section{Accidental zero in the rank-2 $LS$ coefficient}
\label{sec:SM_accidental_zero}

The absence of the $\sigma[3,|M_L|=2]$ contribution from the $L=3$ coefficient $a_2[3,L_f=0]$ in Table~\ref{tb:ak_LS_coupling} is a consequence of an accidental zero of the corresponding Wigner $3j$ symbol. For rank $k=2$, the relevant symbol has the closed form~\cite[Table~2.4, p.~76]{zar26a}
\begin{equation}
{\begin{pmatrix} L & L & 2 \\ M_L & -M_L & 0 \end{pmatrix}}
=
\frac{(-1)^{L-M_L}\left[3M_L^2-L(L+1)\right]}
{\sqrt{L(L+1)(2L-1)(2L+1)(2L+3)}} .
\label{eq:SM_3j_rank2}
\end{equation}

The factor $3M_L^2-L(L+1)$ is the diagonal
matrix element of the quadrupole operator
$3L_z^2-\mathbf L^2$ in the state $|LM_L\rangle$
(in units of $\hbar=1$). Thus, its vanishing
corresponds to a zero diagonal quadrupole
moment of that magnetic substate, rather than
an additional angular-momentum selection rule.

For $L=3$ and $|M_L|=2$, $3M_L^2=L(L+1)=12$, and therefore
\begin{equation}
{\begin{pmatrix}3&3&2\\2&-2&0\end{pmatrix}}=0 .
\label{eq:SM_3j_accidental_zero}
\end{equation}
Consequently, $\sigma[3,|M_L|=2]$ makes no contribution to $a_2[3,L_f=0]$, as seen explicitly in Table~\ref{tb:ak_LS_coupling}. This is an accidental algebraic zero of a single multipole coefficient, rather than a magnetic-substate selection rule: the same partial production cross section remains present in the higher-rank coefficients $a_4[3,L_f=0]$ and $a_6[3,L_f=0]$ and therefore contributes to the complete AAD. The distinction is important because the exact zero-degree filtering derived in the Letter results instead from the coherent sum over all allowed even ranks. The same orbital $3j$ factor enters the hybrid coefficient multiplicatively, so the accidental zero also removes the $\sigma[3,|M_L|=2]$ contribution from the $L=3$, $J=\frac72$ hybrid $a_2$ coefficient in Table~\ref{tb:ak_hybrid_coupling}.

An analogous accidental zero occurs in $LSJ$ coupling,
where the rank-$2$ alignment coefficient contains the
Wigner $3j$ symbol
${\begin{pmatrix}J&J&2\\M_J&-M_J&0\end{pmatrix}}$.
Its numerator is proportional to $3M_J^2-J(J+1)$,
which vanishes for the first nontrivial half-integer
solution $J=\frac{25}{2}$, $|M_J|=\frac{15}{2}$.
Thus, accidental rank-$2$ zeros are not restricted to
integer orbital angular momenta.

To our knowledge, the vanishing of a rank-$2$ contribution
from an individual magnetic substate due to an accidental
$3j$ zero has not been experimentally demonstrated.
Its observation would provide a direct probe of the quadrupole moment of an individual magnetic substate, provided the $|M_L|=2$ population can be independently established and its absence from the rank-2 anisotropy coefficient demonstrated.

\section{Magnetic-substate-resolved geometrical angular distributions}
\label{SM:sec_AADs}
\begin{figure*}[t]
\centering
\includegraphics[width=0.32\textwidth,trim=0 0 0 5,clip]{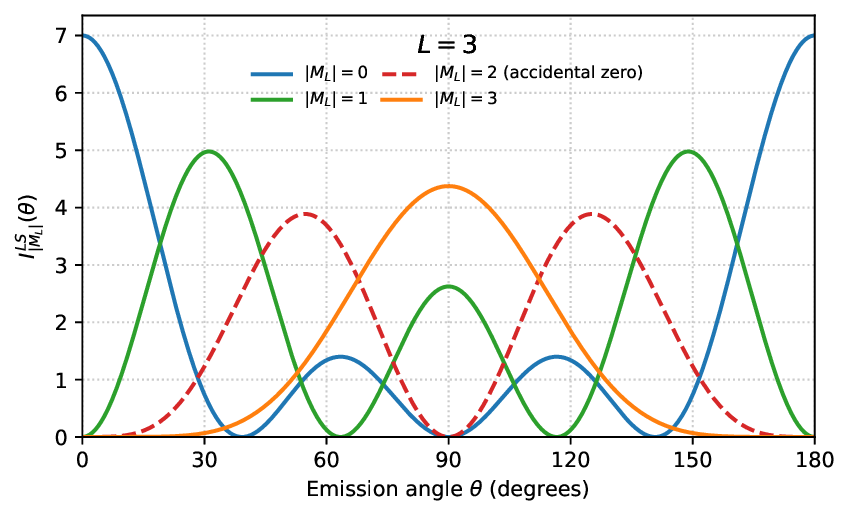}
\hfill
\includegraphics[width=0.32\textwidth,trim=0 0 0 5,clip]{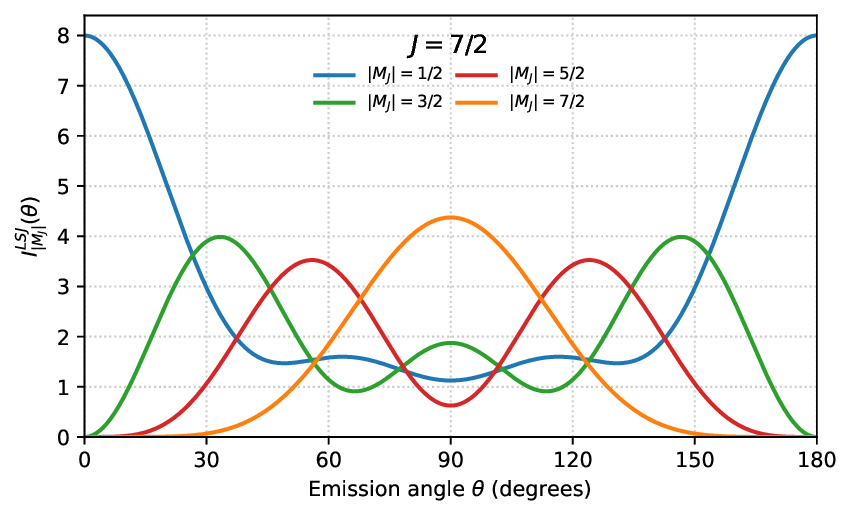}
\hfill
\includegraphics[width=0.32\textwidth,trim=0 0 0 5,clip]{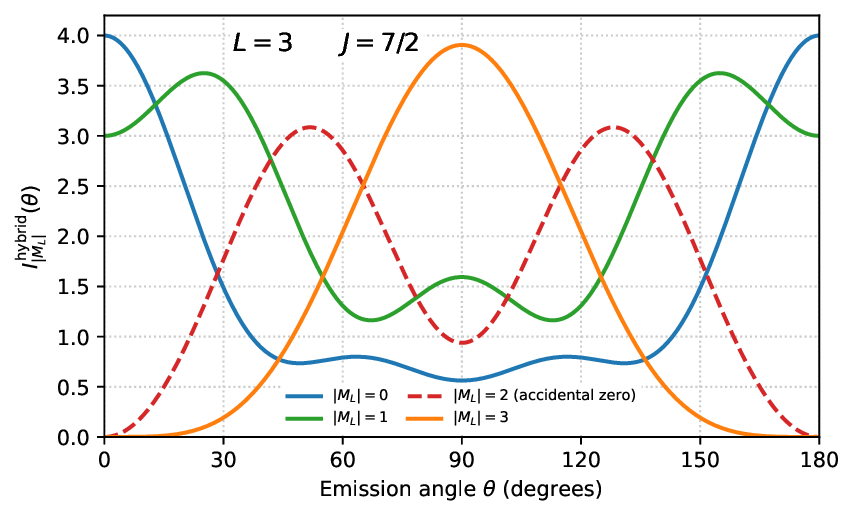}
\caption{Same as Fig.~\ref{fig:comparison_polar_L3_J72}, but for Cartesian representations. The plotting code used to generate this figure was prepared with assistance from ChatGPT (OpenAI) and independently verified by the author.}
\label{fig:comparison_cartesian_L3_J72}
\end{figure*}

The distributions in Figs.~\ref{fig:comparison_polar_L3_J72}
and \ref{fig:comparison_cartesian_L3_J72} illustrate the geometry
of individual magnetic-substate sectors, not AADs for a particular
collision system. Each curve selects one sector by setting its partial
production cross section to unity and all others to zero, without
assuming equally populated substates. The curves share a relative
scale within each coupling panel, but the three panels use independent
scales. In the polar plots the radial coordinate is
$r(\theta)=I_{|M|}(\theta)$, with $0\leq\theta<2\pi$ tracing a
meridional section of an axially symmetric intensity, not an
azimuthal projection or average. The Cartesian plots show the same
functions against $\theta$. The collinear geometrical factors follow below.

For the $L_f=0$ and $J_f=0$ transitions considered here, the
three full angular-dependent SDCSs can be written in terms of the
geometrical intensities. In pure $LS$ coupling, the expression is
\begin{subequations}
\begin{align}
\lfrac{d\sigma_A^{LS}}{d\Omega}
[L\rightarrow L_f=0](\theta)
&=\frac{\xi[L]}{4\pi}\sum_{|M_L|=0}^{L}\sigma[L,|M_L|]\,I^{LS}_{|M_L|}(\theta).
\label{eq:SM_LS_SDCS_intensity}
\end{align}
Here $\sigma[L,|M_L|]$ is the production cross section \emph{per}
magnetic substate, so that the two reflection-related substates
$M_L=\pm|M_L|$ contribute separately for $|M_L|>0$.
For pure $LSJ$ and hybrid $LS/LSJ$ coupling, respectively,
\begin{align}
\lfrac{d\sigma_A^{LSJ}}{d\Omega}[J\rightarrow J_f=0](\theta)
&=\frac{\xi[J]}{4\pi}\sum_{|M_J|=\frac12}^{J}\sigma[J,|M_J|]\,I^{LSJ}_{|M_J|}(\theta),\label{eq:SM_LSJ_SDCS_intensity}\\
\lfrac{d\sigma_A^{\rm hybrid}}{d\Omega}[J\rightarrow J_f=0](\theta)
&=\frac{\xi[J]}{4\pi}\frac{\sigma[J]}{\sigma[L]}\sum_{|M_L|=0}^{L}\sigma[L,|M_L|]\,I^{\rm hybrid}_{|M_L|}(\theta).\label{eq:SM_hybrid_SDCS_intensity}
\end{align}
\end{subequations}
In the latter expression the common Percival--Seaton factor is
$\sigma[J]/\sigma[L]=(2J+1)/[(2L+1)(2S+1)]$; for the plotted
$S=\frac12$, $J=L+\frac12$ case it is $(L+1)/(2L+1)$.

The geometrical intensities in all three schemes are finite even-rank
Legendre expansions. Introducing their coefficients $b_k$ in parallel,
we write
\begin{subequations}
\begin{align}
I^{LS}_{|M_L|}(\theta)&=\sum_{\substack{k=0\\k\,\mathrm{even}}}^{2L} b_k[L,|M_L|]P_k(\cos\theta),\label{eq:SM_bk_LS_intensity}\\
I^{LSJ}_{|M_J|}(\theta)&=\sum_{\substack{k=0\\k\,\mathrm{even}}}^{2J} b_k[J,|M_J|]P_k(\cos\theta),\label{eq:SM_bk_LSJ_intensity}\\
I^{\rm hybrid}_{|M_L|}(\theta)&=\sum_{\substack{k=0\\k\,\mathrm{even}}}^{k_{\max}} b_k[J,L,|M_L|]P_k(\cos\theta),\label{eq:SM_bk_hybrid_intensity}
\end{align}
\end{subequations}
where $k_{\max}$ in the hybrid case is the highest allowed even
rank, and the spin $S$ in $b_k[J,L,|M_L|]$ is held fixed
($S=\frac12$ for the figures). The connection with the anisotropy
coefficients in Tables~\ref{tb:ak_LS_coupling}--\ref{tb:ak_hybrid_coupling} is
\begin{subequations}
\begin{align}
\sigma[L]\,a_k[L,L_f=0]&=\sum_{\mu=0}^{L}b_k[L,\mu]\,\sigma[L,\mu],\label{eq:SM_ak_bk_LS}\\
\sigma[J]\,a_k[J,J_f=0]&=\sum_{\mu=\frac12}^{J}b_k[J,\mu]\,\sigma[J,\mu],\label{eq:SM_ak_bk_LSJ}\\
\sigma[L]\,a_k[L,S,J,J_f=0]&=\sum_{\mu=0}^{L}b_k[J,L,\mu]\,\sigma[L,\mu].\label{eq:SM_ak_bk_hybrid}
\end{align}
\end{subequations}
from which the selected $b_k$ coefficients can be extracted by direct inspection. Thus,
to select the contribution of a single sector $\mu_0$, set
$\sigma[X,\mu]=\delta_{\mu,\mu_0}$, with $X=L$ for $LS$
and hybrid coupling and $X=J$ for $LSJ$ coupling. For each
$k>0$, $b_k$ is the factor outside the square brackets in the
corresponding table entry multiplied by the coefficient of the
selected partial cross section inside the brackets. For $k=0$, $b_0$ is the number of substates in
the selected sector: $1$ for $M_L=0$ and $2$ for a nonzero
$|M_L|$ or any half-integer $|M_J|$. After removal of the
common SDCS factors $\xi/(4\pi)$ and, for hybrid coupling,
$\sigma[J]/\sigma[L]$, the resulting functions are exactly
those plotted in Figs.~\ref{fig:comparison_polar_L3_J72} and
\ref{fig:comparison_cartesian_L3_J72}. Their explicit
coefficients for $L=3$, $S=\frac12$, $J=\frac72$ are collected
in Table~\ref{tb:SM_plotted_Legendre_coefficients}.

For pure $LS$ coupling with $L_f=0$, the Auger electron
has the unique orbital angular momentum $l=L$. Selecting an
individual orbital magnetic-substate contribution in the
$LS$ anisotropy coefficients gives
\begin{align}
I^{LS}_{|M_L|}(\theta)
&=(2-\delta_{|M_L|,0})(2L+1)
\sum_{\substack{k=0\\k\,\mathrm{even}}}^{2L}
(-1)^{|M_L|}(2k+1)
\begin{pmatrix}
L & L & k\\
0 & 0 & 0
\end{pmatrix}
\begin{pmatrix}
L & L & k\\
|M_L| & -|M_L| & 0
\end{pmatrix}
P_k(\cos\theta).
\label{eq:SM_geometrical_LS}
\end{align}%
The distinct intensities are labeled by $|M_L|=0,1,\ldots,L$. The factor $(2-\delta_{|M_L|,0})$ accounts for the two reflection-related substates when $|M_L|>0$. Since only $P_0$ survives angular integration, $\int I^{LS}_{|M_L|}(\theta)\,d\Omega=4\pi(2-\delta_{|M_L|,0})$.
At the collinear angles, summing the even-rank coefficients
as in Table~\ref{tb:ak_LS_coupling} gives
{
\begin{align}
I^{LS}_{|M_L|}(\theta_0)
=(2L+1)\delta_{|M_L|,0}.
\label{eq:SM_geometrical_LS_collinear}
\end{align}}%
Thus, for the $L=3$ distributions plotted in
Fig.~\ref{fig:comparison_polar_L3_J72}, the $M_L=0$
curve has the collinear value $2L+1=7$,
whereas all $|M_L|>0$ curves vanish there.

For pure $LSJ$ coupling with $J_f=0$, each folded
$|M_J|$ sector contains the two reflection-related
substates $M_J=\pm|M_J|$. Its geometrical intensity is
{
\begin{align}
I^{LSJ}_{|M_J|}(\theta)
&=2(2J+1)
\sum_{\substack{k=0\\k\,\mathrm{even}}}^{2J}
(-1)^{\frac12-|M_J|}(2k+1)
\begin{pmatrix}
J & J & k\\
\frac12 & -\frac12 & 0
\end{pmatrix}
\begin{pmatrix}
J & J & k\\
|M_J| & -|M_J| & 0
\end{pmatrix}
P_k(\cos\theta).
\label{eq:SM_geometrical_LSJ}
\end{align}}%

Here $M_J=-J,-J+1,\ldots,J$, and the distinct
intensities are labeled by
$|M_J|=\frac12,\frac32,\ldots,J$.
Integration over the full solid angle gives
$\int I^{LSJ}_{|M_J|}(\theta)\,d\Omega=8\pi$,
since each $|M_J|$ represents two magnetic
substates. At the collinear angles, only
$|M_J|=\frac12$ contributes, giving
{
\begin{align}
I^{LSJ}_{|M_J|}(\theta_0)
=(2J+1)\delta_{|M_J|,\frac12}.
\label{eq:SM_geometrical_LSJ_collinear}
\end{align}}%
Accordingly, for $J=7/2$ the $|M_J|=1/2$ curve
in Fig.~\ref{fig:comparison_polar_L3_J72} has the
collinear value $2J+1=8$, while the remaining
$|M_J|$ sectors vanish.

In the hybrid case, the initial $LS$ production is
resolved in $|M_L|$ and then projected onto the selected $J$
before its $LSJ$ Auger decay. For $J_f=0$, the resulting
geometrical intensity is
{
\begin{align}
I^{\rm hybrid}_{|M_L|}(\theta)
&=(2-\delta_{|M_L|,0})
(-1)^{S+2J-\frac12-|M_L|}
(2L+1)(2J+1)
\nonumber\\&\quad\times
\sum_{\substack{k=0\\k\,\mathrm{even}}}^{2J}
(2k+1)
\begin{Bmatrix}
J & J & k\\
L & L & S
\end{Bmatrix}
\begin{pmatrix}
J & J & k\\
\frac12 & -\frac12 & 0
\end{pmatrix}
\begin{pmatrix}
L & L & k\\
|M_L| & -|M_L| & 0
\end{pmatrix}
P_k(\cos\theta).
\label{eq:SM_geometrical_hybrid}
\end{align}}%
Here $M_L=-L,-L+1,\ldots,L$, and the distinct
intensities are labeled by $|M_L|=0,1,\ldots,L$.
Integration over the full solid angle gives
$\int I^{\rm hybrid}_{|M_L|}(\theta)\,d\Omega
=4\pi(2-\delta_{|M_L|,0})$.

These distributions include the geometrical
redistribution associated with the projection onto
the selected fine-structure level $J$, but contain
no collision-dependent relative weighting between
the different $|M_L|$ sectors. For $S=\frac12$,
$J=L+\frac12$, and $J_f=0$, their collinear values
reduce to
{
\begin{align}
I^{\rm hybrid}_{|M_L|}(\theta_0)
=
\begin{cases}
L+1, & |M_L|=0,\\
L, & |M_L|=1,\\
0, & |M_L|>1,
\end{cases}
\label{eq:SM_geometrical_hybrid_collinear}
\end{align}}%
so that for $L=3$ the two surviving curves in
Fig.~\ref{fig:comparison_polar_L3_J72} have collinear
values $4$ and $3$, respectively.

A physical AAD is recovered only after the separately displayed
geometrical distributions are weighted by their corresponding
magnetic-substate production cross sections and summed over
the contributing sectors.
In the hybrid case, the weighted sum must also be multiplied
by the Auger factor $\xi[J]/(4\pi)$ and the common
Percival--Seaton projection factor
$\sigma[J]/\sigma[L]=(L+1)/(2L+1)$ to recover the
absolute SDCS in Eq.~\eqref{eq:hybrid_Jf0_Shalf_JLplus_SDCS} of the main text.
Figure~\ref{fig:comparison_polar_L3_J72} therefore visualizes
the angular response of each magnetic-substate sector rather
than the populations produced by any particular collision.

For the particular $L=3$, $S=\frac12$, $J=\frac72$
case, the expansions terminate at $k=6$, and the $b_k$
in Table~\ref{tb:SM_plotted_Legendre_coefficients} specify
all twelve functions plotted in Figs.~\ref{fig:comparison_polar_L3_J72}
and \ref{fig:comparison_cartesian_L3_J72}.
For example, the $LS$ contribution $|M_L|=2$ has no rank-2 term,
because the coefficient of $\sigma[3,|M_L|=2]$ vanishes in $a_2$ of
Table~\ref{tb:ak_LS_coupling}; the coefficients $-7$ and $6$ in
$a_4$ and $a_6$ give
\begin{equation}
I^{LS}_{2}(\theta)=2-\frac{42}{11}P_4(\cos\theta)+\frac{20}{11}P_6(\cos\theta).
\label{eq:SM_plotted_LS_M2}
\end{equation}
This is the dashed $LS$ curve, whose rank-2 coefficient vanishes
accidentally even though the full intensity does not vanish at
noncollinear angles.

\begin{table}[H]
\centering
\caption{Legendre coefficients of the twelve geometrical intensities plotted in Figs.~\ref{fig:comparison_polar_L3_J72} and \ref{fig:comparison_cartesian_L3_J72}, for $L=3$ in $LS$ coupling, $J=\frac72$ in $LSJ$ coupling, and $L=3$, $S=\frac12$, $J=\frac72$ in hybrid $LS/LSJ$ coupling. Here $\mu=|M_L|$ for $LS$ and hybrid coupling and $\mu=|M_J|$ for $LSJ$ coupling. The coefficients are extracted from Tables~\ref{tb:ak_LS_coupling}--\ref{tb:ak_hybrid_coupling} by the magnetic-substate selection procedure described above; the common branching and projection factors have been removed.}
\label{tb:SM_plotted_Legendre_coefficients}
{\renewcommand{\arraystretch}{1.35}
\setlength{\tabcolsep}{14pt}
\begin{tabular}{c|c|rrrr}
\hline\hline
Coupling & $\mu$ & $b_0$ & $b_2$ & $b_4$ & $b_6$ \\
\hline
$LS$ & $0$ & $1$ & $\frac43$ & $\frac{18}{11}$ & $\frac{100}{33}$ \\
 & $1$ & $2$ & $2$ & $\frac6{11}$ & $-\frac{50}{11}$ \\
 & $2$ & $2$ & $0$ & $-\frac{42}{11}$ & $\frac{20}{11}$ \\
 & $3$ & $2$ & $-\frac{10}3$ & $\frac{18}{11}$ & $-\frac{10}{33}$ \\
\hline
$LSJ$ & $\frac12$ & $2$ & $\frac{50}{21}$ & $\frac{162}{77}$ & $\frac{50}{33}$ \\
 & $\frac32$ & $2$ & $\frac{10}7$ & $-\frac{54}{77}$ & $-\frac{30}{11}$ \\
 & $\frac52$ & $2$ & $-\frac{10}{21}$ & $-\frac{234}{77}$ & $\frac{50}{33}$ \\
 & $\frac72$ & $2$ & $-\frac{10}3$ & $\frac{18}{11}$ & $-\frac{10}{33}$ \\
\hline
Hybrid & $0$ & $1$ & $\frac{25}{21}$ & $\frac{81}{77}$ & $\frac{25}{33}$ \\
 & $1$ & $2$ & $\frac{25}{14}$ & $\frac{27}{77}$ & $-\frac{25}{22}$ \\
 & $2$ & $2$ & $0$ & $-\frac{27}{11}$ & $\frac5{11}$ \\
 & $3$ & $2$ & $-\frac{125}{42}$ & $\frac{81}{77}$ & $-\frac5{66}$ \\
\hline\hline
\end{tabular}}
\end{table}
The sum over all four sectors is angle independent, giving $7$
in $LS$, $8$ in $LSJ$, and $7$ in hybrid coupling. At $\theta_0$
the corresponding sector intensities are $(7,0,0,0)$,
$(8,0,0,0)$, and $(4,3,0,0)$, respectively, in the order
listed in the table.

\vfill
\newpage

\section{Angular-momentum contraction identities}
\label{SM:sec_contraction_identities}
For convenient reference and possible applications beyond the present problem, we collect below the three Wigner-symbol contraction identities derived in the preceding sections, expressed independently of their physical application.

Throughout,
$\hat x\equiv\sqrt{2x+1}$, and all angular momenta and
projections satisfy the usual triangle and selection rules.
The orbital angular momenta $l$ and $l'$ have the same
parity, while $j=l\pm\frac12$ and $j'=l'\pm\frac12$.
The angular momenta $L$ and $S$ are coupled to $J$,
with all other angular momenta satisfying the triangle
conditions imposed by the Wigner symbols.
Consequently, the $3j$ symbol
$\begin{pmatrix}l&l'&k\\0&0&0\end{pmatrix}$
vanishes for odd $k$, so that the unrestricted sum
$\sum_k$ is equivalent to a sum over even ranks.
All expressions use the Condon--Shortley phase convention.
The identities are presented in order of increasing numbers of \(6j\) symbols in the contracted products.\\

\begin{subequations}
\paragraph*{$3j$--$3j$--$6j$ contraction:}
{\small
\begin{align}
&\sum_k\hat k^2
\begin{pmatrix}L&L&k\\M&-M&0\end{pmatrix}
\begin{pmatrix}l&l'&k\\0&0&0\end{pmatrix}
\begin{Bmatrix}L&l&L_f\\l'&L&k\end{Bmatrix}
=
(-1)^{L_f+M}
\begin{pmatrix}L&l&L_f\\M&0&-M\end{pmatrix}
\begin{pmatrix}L&l'&L_f\\M&0&-M\end{pmatrix}.
\label{eq:SM_collected_first}
\end{align}}

\paragraph*{$3j$--$3j$--$6j$--$6j$ contraction:}
{\small\setlength{\arraycolsep}{1pt}
\begin{align}
&\sum_k\hat k^2
\begin{pmatrix}J&J&k\\M&-M&0\end{pmatrix}
\begin{pmatrix}l&l'&k\\0&0&0\end{pmatrix}
\begin{Bmatrix}J&j&J_f\\j'&J&k\end{Bmatrix}
\begin{Bmatrix}l&j&\frac12\\j'&l'&k\end{Bmatrix}
=
\frac{1}{2\,\hat l\,\hat l'}\sum_{s=\pm\frac12}
(-1)^{J_f+M-\frac12+(j-j')(\frac32-s)}
\begin{pmatrix}J&j&J_f\\M&s&-(M+s)\end{pmatrix}
\begin{pmatrix}J&j'&J_f\\M&s&-(M+s)\end{pmatrix}.
\label{eq:SM_collected_second}
\end{align}}

\paragraph*{$3j$--$3j$--$6j$--$6j$--$6j$ contraction:}
{\small
\begin{align}
\sum_k&(-1)^k\hat k^2
\begin{pmatrix}L&L&k\\M&-M&0\end{pmatrix}
\begin{pmatrix}l&l'&k\\0&0&0\end{pmatrix}
\begin{Bmatrix}L&J&S\\J&L&k\end{Bmatrix}
\begin{Bmatrix}J&j&J_f\\j'&J&k\end{Bmatrix}
\begin{Bmatrix}l&j&\frac12\\j'&l'&k\end{Bmatrix}
\nonumber\\[-2pt]
&\quad=\frac{(-1)^{J_f+M-S-\frac12}}{2\,\hat l\,\hat l'}
\sum_{M_S=-S}^{S}
\begin{pmatrix}S&L&J\\M_S&M&-(M+M_S)\end{pmatrix}^{\!2}
\nonumber\\[-2pt]
&\qquad\times
\sum_{s=\pm\frac12}
(-1)^{(j-j')(\frac32-s)}
\begin{pmatrix}J&j&J_f\\M+M_S&s&-(M+M_S+s)\end{pmatrix}
\begin{pmatrix}J&j'&J_f\\M+M_S&s&-(M+M_S+s)\end{pmatrix}.
\label{eq:SM_collected_third}
\end{align}}
\end{subequations}

\end{document}